\documentclass{aa}  

\usepackage{graphicx}
\usepackage{txfonts}
\usepackage{amsmath}
\usepackage{placeins}
\usepackage[hidelinks]{hyperref}
\graphicspath{{figures/}}
\newcommand{\msun}{\mathrm{M}_{\odot}}
\newcommand{\pI}{Paper~I}
\newcommand{\pII}{Paper~II}
\newcommand{\mnsc}{M_{\rm NSC}}
\newcommand{\mstar}{M_{\star}}
\newcommand{\ndet}{N_{\rm det}}
\newcommand{\fimri}{f_{\rm IMRI}}
\newcommand{\NoGasNdet}{2.2}
\newcommand{\NoGasNall}{2.1}
\newcommand{\NoGasFimri}{2.3}
\newcommand{\NoGasMrg}{39{\,}874}
\newcommand{\NoGasFcoal}{99}
\newcommand{\NoGasNdetTen}{0.68}
\newcommand{\NoGasFimriTen}{1}
\newcommand{\NoGasNimri}{0.05}
\newcommand{\NoGasNcomp}{2.19}
\newcommand{\GasNdet}{2.3}
\newcommand{\GasNsmf}{0.76}
\newcommand{\GasNall}{2.4}
\newcommand{\GasFimri}{23}
\newcommand{\GasNa}{2.4}
\newcommand{\GasMrg}{45{\,}442}
\newcommand{\GasFcoal}{92}
\newcommand{\GasNdetTen}{0.71}
\newcommand{\GasNdetTenHalf}{1.23}
\newcommand{\GasFimriTen}{24}
\newcommand{\GasFcl}{7}
\newcommand{\GasNimri}{0.52}
\newcommand{\GasNcomp}{1.76}
\newcommand{\GasFimriA}{26}
\newcommand{\FastNdet}{1.4}
\newcommand{\FastFimri}{37}
\newcommand{\FastNa}{1.8}
\newcommand{\FastFcoal}{53}
\newcommand{\FastNimri}{0.53}
\newcommand{\EddNdet}{0.8}
\newcommand{\EddFimri}{53}
\newcommand{\EddNimri}{0.43}
\newcommand{\EarlyNdet}{5.2}
\newcommand{\LateNdet}{1.3}
\newcommand{\KickLowNdet}{2.4}
\newcommand{\KickHighNdet}{2.3}
\newcommand{\DelayLongNdet}{1.3}
\newcommand{\DelayLongFimri}{46}
\newcommand{\DelayLongFov}{37}
\newcommand{\DelayLongFovImri}{35}
\newcommand{\DelayLongFovUnw}{29}
\newcommand{\BurstNdet}{1.7}
\newcommand{\BurstFimri}{27}
\newcommand{\CapGlobalNdet}{2.3}
\newcommand{\FastGlobalNdet}{1.2}
\newcommand{\FastGlobalFimri}{30}
\newcommand{\DelayVeryLongNdet}{0.3}
\newcommand{\DelayVeryLongFimri}{80}
\newcommand{\InsituNdet}{0.4}
\newcommand{\InsituFimri}{22}
\newcommand{\InsituNdetTen}{0.21}
\newcommand{\InsituPimri}{9}
\newcommand{\InsituPimriSmf}{5}
\newcommand{\NoGasInsituFimri}{0.9}
\newcommand{\PreNdet}{4.6}
\newcommand{\PreFimri}{40}
\newcommand{\SeedCapNdet}{2.2}
\newcommand{\DelayQhalfNdet}{1.9}
\newcommand{\DelayQhalfFimri}{20}
\newcommand{\DelayQoneNdet}{1.6}
\newcommand{\DelayQoneFimri}{14}
\newcommand{\MassOrderFimri}{27}
\newcommand{\NoGasMassOrderFimri}{1.6}
\newcommand{\NoLowNdet}{1.1}
\newcommand{\NoLowFimri}{19}
\newcommand{\NoGasNoLowFimri}{1.2}
\newcommand{\LogSeedFimri}{28}
\newcommand{\NoGasLogSeedFimri}{4.9}
\newcommand{\CombNdet}{0.4}
\newcommand{\CombFimri}{17}
\newcommand{\CombPimri}{6}
\newcommand{\NoGasCombNdet}{0.5}
\newcommand{\NoGasCombFimri}{0.4}
\newcommand{\RetainAllNdet}{2.6}
\newcommand{\RetainAllFimri}{28}
\newcommand{\NoGasKickNdet}{2.6}
\newcommand{\Nmulti}{23{\,}538}
\newcommand{\Nthree}{10{\,}746}
\newcommand{\NmultiHalf}{10{\,}430}
\newcommand{\NmultiDouble}{47{\,}811}
\newcommand{\NmultiQuarter}{4{\,}163}
\newcommand{\NmultiHigh}{22{\,}507}
\newcommand{\Ngal}{600{\,}000}
\newcommand{\Nnsc}{176{\,}942}
\newcommand{\Ncl}{621{\,}565}
\newcommand{\GasNimriPrec}{0.521}
\newcommand{\NoGasNimriPrec}{0.0514}
\newcommand{\LRimri}{6.3}
\newcommand{\LRnone}{1.6}
\newcommand{\FimriErrMax}{0.6}

\AtBeginDocument{%
  \nolinenumbers
  \let\linenumbers\nolinenumbers
}

\begin{document}

\title{Formation of supermassive black holes in galactic nuclei}
\subtitle{III. Merging intermediate-mass black holes and intermediate-mass ratio inspirals as LISA probes of seed growth}
\titlerunning{LISA binaries from IMBHs delivered by star clusters}

   \author{Abbas Askar\inst{1}\corrauth{askar@camk.edu.pl}        %
        }

   \institute{Nicolaus Copernicus Astronomical Center, Polish Academy of Sciences, ul. Bartycka 18, 00-716 Warsaw, Poland}

   \date{}

\abstract
{Intermediate-mass black holes (IMBHs) formed in dense star clusters can reach galactic centres when their host clusters sink by dynamical friction and merge into nuclear star clusters (NSCs). These IMBHs could seed supermassive black holes or contribute to their subsequent growth.}
{We predict the number and properties of mergers detectable with the Laser Interferometer Space Antenna (LISA) when multiple IMBHs reach the same nucleus, and assess whether these observations could constrain this formation and growth scenario.}
{We extend our population synthesis of galaxies and NSCs to follow IMBH delivery, central black hole growth through gas accretion, mergers, and gravitational-wave recoil. We compute expected LISA detections for 42 models.}
{In our fiducial model, the central black hole doubles its mass every 300\,Myr, corresponding to about 10\% of the Eddington rate. We expect \GasNdet\ detections in four years using the present-day number density of galaxies, or \GasNsmf\ using the observed number density of galaxies of the same stellar mass at the merger redshift. For NSCs assembled between redshifts 4 and 1, our models give 0.1--6 detections, depending mainly on how many IMBHs reach the nucleus and when they arrive. Gas accretion increases the fraction of detected heavy intermediate-mass ratio inspirals (IMRIs; mass ratios $10^{-4}\leq q<10^{-2}$) from \NoGasFimri\% to \GasFimri\%. This difference remains when less favourable assumptions are combined, but with six times fewer detections.}
{LISA could constrain this scenario, although few detections are expected. In our fiducial models, the probability of detecting at least one IMRI in four years is 41\% with accretion and 5\% without it. However, IMBHs merging with a pre-existing massive black hole also produce IMRIs. A high IMRI fraction alone would therefore not establish growth of a delivered seed by gas accretion. Other formation channels and model uncertainties must also be considered.}

\keywords{galaxies: nuclei -- galaxies: star clusters: general -- gravitational waves -- quasars: supermassive black holes}
\maketitle

\section{Introduction}\label{sec:intro}

The majority of galaxies with stellar masses of $10^8$--$10^{10}\,\msun$ host a nuclear star cluster (NSC), and in many of them the NSC coexists with a massive black hole \citep[BH; see][and references therein]{Neumayer2020,2026arXiv261103090P}. NSCs are the densest stellar systems known. They are built up in two ways: star clusters spiral inwards under dynamical friction and coalesce at the galactic centre \citep{tremaine1975,cd1993,Antonini2012,gnedin2014}, and new stars form in situ from gas channelled into the nucleus \citep{loose1982,milosavljevi2004}.
The origin of the central BHs remains unclear. Supermassive black holes (SMBHs) most likely grew from lower-mass seeds, either remnants of massive stars or heavier objects produced by direct gas collapse \citep{volonteri2010,2013MNRAS.433.1607L,inayoshi2020}.
If the seeds were stellar remnants, BHs of $10^2$--$10^5\,\msun$ must have existed at some point \citep{greene2019rev}. Such intermediate-mass black holes (IMBHs) can also be assembled dynamically in dense star clusters, through runaway stellar collisions, the gradual build-up of stellar-mass BHs through tidal captures and accretion, or repeated BH mergers \citep{Miller02,SPZ02,SPZ04,gurkan2004,Giersz15,rizutto2020,gonzalez2021,dicarlo2021}.
Once formed, BHs in young clusters can keep growing by accreting gas retained in the cluster \citep{vesperini2010,leigh2013}, and IMBHs can additionally grow through collisions with massive stars \citep{2025PhRvD.111f3039B}.
Recent star-by-star simulations of forming globular clusters \citep{2024Sci...384.1488F} and of hierarchical cluster assembly \citep{2024MNRAS.531.3770R,2025MNRAS.543.2130R,2026MNRAS.549ag986R,2025MNRAS.542L..78R}, $N$-body models of massive clusters \citep{2023MNRAS.526..429A,2026arXiv261103812S,2026arXiv260608961S}, and models of very massive star formation through collisions \citep{2021ApJ...908...57E,2023MNRAS.522.4224V,2025A&A...704A.321V,2026A&A...707A..71V,2025MNRAS.543.1023L} predict IMBHs of $10^2$--$10^4\,\msun$ in the densest clusters, and even in Population~III clusters at very high redshift \citep{2026arXiv260703536M}. The high initial densities inferred for the Milky Way globular clusters \citep{2026arXiv260707010D} and the very compact star clusters detected at high redshift with the \textit{James Webb Space Telescope} \citep{2026A&A...710A.235S} suggest that massive dense clusters could have been efficient IMBH factories in the early Universe \citep[for a review, see][]{2023arXiv231112118A}.

Observational evidence for IMBHs is also accumulating. Fast-moving stars in $\omega$~Centauri strongly suggest an IMBH of at least $8\times10^3\,\msun$ \citep{2024Natur.631..285H}, while a BH of $\sim10^5\,\msun$ has been inferred in M31-B023 \citep{2022ApJ...924...48P}. Both clusters are likely stripped nuclei of dwarf galaxies, similar to many BH-hosting ultra-compact dwarfs \citep{2024MNRAS.527.4643M}. IMBH candidates have also been identified in the nuclei of low-mass and bulgeless galaxies \citep{jiang2018,greene2019rev,2024ApJ...971..123D}, although the fraction of such galaxies that host a central BH is still debated \citep{2025ApJ...978...77B,2025ApJ...992..176Z}. Further evidence comes from tidal disruption events associated with IMBH candidates in an off-centre star cluster, a dwarf galaxy, and a galactic halo \citep{2018NatAs...2..656L,2021ApJ...918...46W,2022NatAs...6.1452A,2025arXiv250109580J}. Such events are also predicted for wandering IMBHs formed in early star clusters \citep{2026arXiv261020719W}.

In this series of papers we have explored the idea that the NSC forms before the SMBH, and that the stellar clusters which merge to build the NSC deliver IMBHs to the galactic centre that subsequently seed the SMBH \citep{ebisuzaki2001,spz2006,AMB2014,petts2017,sedda-gualandris2018}. Recent models of cluster populations in cosmological simulations have shown that the most massive clusters can migrate to the centres of galaxies with $\mstar\lesssim10^{10}\,\msun$ and deliver their IMBHs there \citep{2026A&A...709A.109H,2026arXiv260614852T}, while IMBHs brought by less massive clusters can remain wandering in the host galaxy \citep{2025MNRAS.538.2255V}.
In \citet[][hereafter \pI]{askar2021}, we carried out direct $N$-body simulations of merging stellar clusters containing up to three IMBHs, in which the delivered IMBHs formed a binary in the new NSC that hardened, became highly eccentric, and merged through gravitational-wave (GW) emission. In \citet[][hereafter \pII]{2022MNRAS.511.2631A}, we applied these results to an observationally motivated mock population of galaxies, in which each NSC was assembled by aggregating stellar clusters that may or may not contain an IMBH. Since the GW recoil kick received by a merger remnant can exceed the escape speed of the NSC, a seed formed in this way can be ejected. We found that growth of the first delivered IMBH through gas accretion, at about 10\% of the Eddington rate, increases the likelihood of retaining a seed, because the subsequent mergers then have low mass ratios and receive small kicks. With this growth, the population synthesis reproduced the observed BH occupation fractions of nucleated galaxies and the diversity of BH masses at a given NSC mass.

A dense NSC is also a natural site for the in situ formation of an SMBH seed. Runaway stellar collisions, tidal captures, repeated mergers of stellar-mass BHs, and gas accretion in a galactic nucleus can all produce a massive seed \citep{Davies2011,stone2017,das2021,natarajan2021,2022ApJ...929L..22R,2023PhRvD.108h3012K,2023MNRAS.526.4908C,2023MNRAS.523.4227A,2024MNRAS.531..133K,2026ApJ..1006..184N}, and such seeds have been included in cosmological semi-analytic models \citep{2023MNRAS.518.4672S,2025A&A...694A..42L,2025ApJ...991...58K}. \citet{2025A&A...694A..42L} found that cluster infall is needed to explain the NSCs of low-mass galaxies in such models. Both the in situ and the delivery pathways rely on the high densities of star clusters, and it is difficult to distinguish between them with electromagnetic observations of the present-day BH population alone. In \citet{2023arXiv231112118A}, we argued that GW observations offer a more direct test, since the merger history of a seed is imprinted on the GW signals it produces.

The Laser Interferometer Space Antenna \citep[LISA;][]{lisa2017,2024arXiv240207571C} will detect GWs in the millihertz band, where mergers of BHs with total masses of $\sim10^3$--$10^7\,\msun$ can be detected out to high redshifts \citep{1998PhRvD..57.4535F,2023LRR....26....2A}. Predictions for the LISA detection rate of merging massive BHs have mostly been based on semi-analytic models in which BH pairs form after galaxy mergers \citep[e.g.][]{2005ApJ...623...23S,2007MNRAS.377.1711S,2012MNRAS.423.2533B,2016PhRvD..93b4003K,ricarte18,2020ApJ...904...16B,2021MNRAS.500.4095V,2025OJAp....8E..11M}.
Depending on the seed model and the dynamical delays, these predictions range from less than one to thousands of detections during the mission \citep{2026arXiv260500092I}, and seed BHs embedded in NSCs can merge much faster, raising the merger rate by orders of magnitude \citep{2025ApJ...981..203M,2026arXiv261038767P}. Models that follow light or medium-weight seeds \citep{2023MNRAS.525.1479D,2025MNRAS.536.2783E,2026A&A...706A.196S,2026A&A...714A.516D} predict a population of mergers with total masses below $10^5\,\msun$, but they do not include IMBHs that are delivered by infalling star clusters. 
\citet{matsubayashi2004} proposed that the GW signals from merging IMBHs could distinguish between hierarchical growth from many IMBHs and the growth of a single dominant seed. The coalescence of IMBH binaries formed in clusters or in colliding clusters was considered by \citet{amaro2006}, \citet{fregeau2006}, and \citet{rasskazov2019}, while \citet{2022ApJ...939...97F} computed the LISA rate of mergers between pre-existing SMBHs and IMBHs delivered by disrupted star clusters. Similar to the capture of stellar-mass BHs by massive central BHs \citep{sig1997}, IMBHs can produce intermediate-mass ratio inspirals \citep[IMRIs;][]{as2007,2018LRR....21....4A} when stellar-mass BHs merge with them \citep{clifford2004,fragione2018d,sedda2020aschen,2025ApJ...988...15L,2025ApJ...986..155T}, or when they themselves spiral into an SMBH \citep{2024A&A...685A.123H,2024arXiv240711293T,2025arXiv251009743S}, and compact objects inside supermassive stars could produce inspirals that probe a different seeding channel \citep{raveh2021}. LISA could also reveal IMBHs indirectly via the Doppler modulation of stellar-mass BH binaries orbiting them \citep{2022PhRvD.105l4048S}.

In this paper, we further build on the results of \pII\ and consider the nuclei that receive more than one IMBH. In our model, the second delivered IMBH forms a binary with the resident central BH, which can subsequently merge through GW emission. Depending on whether and how much the resident BH has grown since it was delivered, the binary can be a comparable-mass IMBH binary or an IMRI in which an IMBH spirals into a seed of $10^5$--$10^7\,\msun$.
We refer to the latter as heavy IMRIs where needed, to distinguish them from the IMRIs of stellar-mass BHs into IMBHs discussed above. We create a mock catalogue of mergers, estimate their detectability with LISA, and investigate how the number and properties of the detections depend on the delivery and growth of the IMBHs. Since these mergers are a direct consequence of the seeding scenario of \pI\ and \pII, LISA could constrain this pathway through the number and properties of these mergers, and we assess which observations would do so. We describe our method in Sect.~\ref{sec:methods}, present the merging binaries, their detectability, and the detection numbers for 42 models in Sect.~\ref{sec:results}, discuss the observational test, other predictions, and caveats in Sect.~\ref{sec:discussion}, and conclude in Sect.~\ref{sec:conclusions}.
\section{Methods}\label{sec:methods}

\subsection{Mock population of galaxies, NSCs, and IMBHs}\label{sec:population}
We use the population synthesis of galaxies, NSCs, and stellar clusters described in Sect.~2 of \pII, and summarise here the ingredients relevant to the GW predictions. We sample \Ngal\ galaxy stellar masses between $10^7$ and $10^{11.5}\,\msun$ from the local galaxy stellar mass function (GSMF) of \citet{Baldry2012}, and assign each galaxy (30\% early-type, 70\% late-type) an NSC according to the mass- and type-dependent nucleation fractions of \citet{Neumayer2020}. NSC masses are drawn from the relation $\log_{10}(\mnsc/\msun)=0.92\log_{10}(\mstar/10^9\,\msun)+6.13$ \citep{Neumayer2020}, with a mean offset of $-0.05$\,dex (as in \pII) and a scatter of 0.3\,dex, and effective radii from the relations of \citet{Georgiev2016}. Each of the \Nnsc\ NSCs more massive than $10^5\,\msun$ is built by aggregating stellar clusters drawn from an approximately log-normal mass function \citep[see Appendix~\ref{app:models}; motivated by][]{Schaerer2011} until their total mass equals the NSC mass (\Ncl\ clusters in total).

Every cluster is assigned a mass-dependent probability of containing an IMBH that it can deliver to the NSC. We use the values in Table~1 of \pII, derived from the MOCCA-SURVEY Database I for low natal kicks: 0.14, 0.16, 0.25, 0.25, and 0.33 for cluster masses in the intervals separated by $10^5$, $5\times10^5$, $10^6$, and $10^7\,\msun$. The seed mass is drawn from the cluster-mass fractions in Table~2 of \pII\ (between $10^{-4}$ and about $1.5\times10^{-2}$), and seeds below $100\,\msun$ are discarded. Most delivered seeds have masses of a few $10^2$ to a few $10^4\,\msun$, comparable to those found in recent simulations of dense, assembling clusters \citep{2026MNRAS.549ag986R,2026A&A...707A..71V}. Of the delivered seeds, 1.3\% exceed $10^5\,\msun$ (up to $1.3\times10^6\,\msun$); excluding them changes the number of detections by less than 5\% and the IMRI fraction by about one percentage point (Appendix~\ref{app:models}). Since these probabilities combine the formation of an IMBH and its delivery to the nucleus, we refer to them as the IMBH delivery efficiency, $f_{\rm IMBH}$.

\subsection{Delivery, growth, and mergers of IMBHs}\label{sec:evolution}
Following \pII, each cluster arrives in the nucleus at a time drawn uniformly in cosmic time between $z=4$ and $z=1$ (about 4.3\,Gyr in a flat $\Lambda$CDM cosmology with $H_0=69.6\,{\rm km\,s^{-1}\,Mpc^{-1}}$ and $\Omega_{\rm m}=0.286$, used throughout; \citealt{bennett2014}). The first delivered IMBH becomes the central BH of the NSC and can subsequently grow by gas accretion between deliveries. For a central BH below the growth cap, we use a constant mass doubling time $\tau$ (\pII),
\begin{equation}
 M_{\rm BH}(t+\Delta t)=\min\left[M_{\rm BH}(t)\,2^{\Delta t/\tau},\,M_{\rm cap}\right].
 \label{eq:growth}
\end{equation}
For a radiative efficiency $\epsilon=0.1$, Eddington-limited accretion corresponds to an $e$-folding time of $\approx43$\,Myr \citep{madau2014} and hence a mass doubling time of $\approx30$\,Myr. Our fiducial doubling time of $\tau=300$\,Myr therefore corresponds to an average accretion rate of about 10\% of the Eddington rate, and $\tau=30$\,Myr to approximately Eddington-limited accretion. Gas retained in or funnelled into massive clusters and nuclei could sustain such growth \citep{vesperini2010,leigh2013,2026A&A...710A.235S}. Since unlimited exponential growth would produce BHs far more massive than those observed in galaxies of a given mass, we stop the gas accretion at $M_{\rm cap}$, one standard deviation (0.81\,dex) above the BH mass--stellar mass relation for galaxies of all types, $\log_{10}(M_{\rm BH}/\msun)=7.43+1.61\log_{10}(\mstar/3\times10^{10}\,\msun)$ \citep{greene2019rev}, and at most $10^8\,\msun$. This gives $M_{\rm cap}\approx10^{4.3}$, $10^{5.9}$, and $10^{7.5}\,\msun$ for $\mstar=10^8$, $10^9$, and $10^{10}\,\msun$. Mergers can increase the BH mass beyond the cap; such a BH retains its mass but does not accrete further. Delivered IMBHs that are not the central BH do not grow. The cap, based on a local relation, is a prescription rather than a measured limit at the redshifts of our mergers.

When the next IMBH arrives, it forms a binary with the central BH, with masses $m_1\geq m_2$ and mass ratio $q=m_2/m_1$. In \pI, we found that two IMBHs delivered to an NSC form a bound binary within a few tens of Myr, which is hardened by stellar encounters, becomes highly eccentric, and merges within several hundred Myr to a few Gyr.
Similar time-scales have been found for IMBH and massive BH binaries in NSCs, where interactions with the surrounding stars and stellar-mass BHs can shorten them further \citep{Ogiya2020,2021MNRAS.508.1174K,2025ApJ...981..203M,2025MNRAS.539...45S,2026arXiv261038767P,2026A&A...706A.354K}, whereas IMBH binaries can stall in low-density dwarf galaxies without an NSC \citep{2024ApJ...976...22K}.
As in \pII, our fiducial model assumes that the binary merges when the second IMBH arrives, and we test fixed delays of up to 3\,Gyr and mass-ratio-dependent delays that can exceed a Hubble time (Appendix~\ref{app:models}). The merger remnant (of mass $m_1+m_2$) is retained in the NSC if $q\leq0.15$, a threshold derived in Sect.~6.1 of \pI\ from the recoil kicks of moderately spinning BHs and the typical escape speeds of NSCs; otherwise it is ejected, and the next IMBH to arrive becomes the new central BH. Every merger is recorded as a GW event, whether or not its remnant is retained. We also consider models in which we compute the recoil kick of every merger from numerical-relativity fits and compare it with the escape speed of the assembling NSC (Appendix~\ref{app:models}).

\begin{figure*}
\centering
\includegraphics[width=0.95\textwidth]{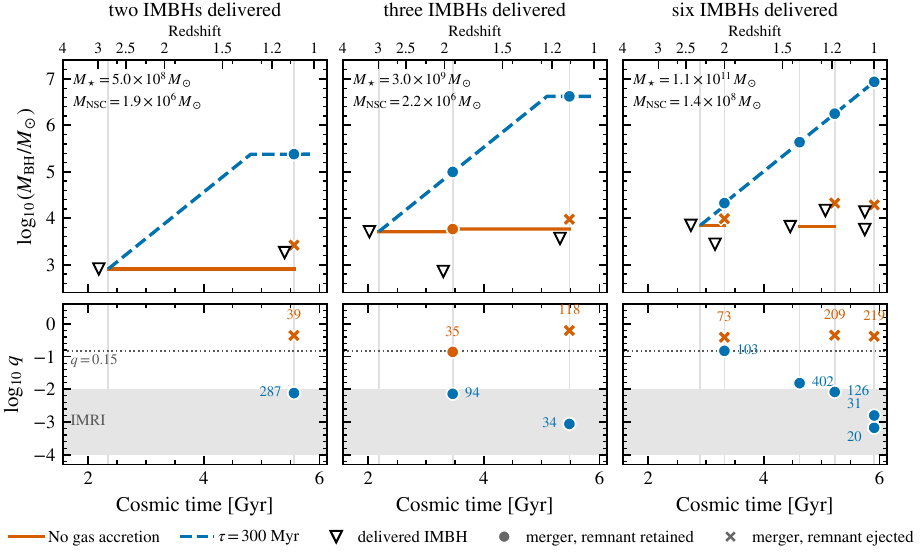}
\caption{Merger histories of three nuclei from our sample, which receive two, three, and six IMBHs, without gas accretion (orange) and with a mass doubling time of $\tau=300$\,Myr (blue). Top: mass of the central BH as a function of cosmic time (redshift on the top axis); open triangles show the masses of the delivered IMBHs, drawn just left of their delivery times (grey vertical lines). Bottom: mass ratio of each merger, labelled with its LISA S/N $\rho$. The shaded band marks the IMRI range $10^{-4}\leq q<10^{-2}$ and the dotted line the retention threshold $q=0.15$. Circles mark mergers whose remnant is retained and crosses mergers whose remnant is ejected. The same delivered IMBHs produce comparable-mass mergers without accretion and IMRIs with accretion.}
\label{fig:examples}
\end{figure*}

Figure~\ref{fig:examples} shows how these rules shape the merger history of three nuclei, with and without gas accretion. Without accretion (orange lines), the central BH has a mass comparable to that of the subsequently delivered IMBHs, most mergers have $q\gtrsim0.15$, and the remnants are usually ejected, so that a nucleus can lose its seed several times. With accretion (blue lines), the central BH becomes one to three orders of magnitude more massive before the next IMBH arrives, so most of the same IMBHs merge with it at $q\sim10^{-4}$--$10^{-2}$, the remnants are retained, and every later delivery adds another merger to the history of the same seed. The middle panel shows that growth does not always make a merger louder: the final merger, on to a central BH of $4\times10^6\,\msun$, has an S/N of 34 compared with 118 without accretion, because it occurs below the most sensitive part of the LISA band.

\subsection{LISA signal-to-noise ratio}\label{sec:snr}
For each merger at redshift $z$ and luminosity distance $D_{\rm L}$, we compute the sky-, polarisation-, and inclination-averaged signal-to-noise ratio (S/N) of the inspiral, $\rho$,
\begin{equation}
 \rho^2=\frac{16}{5}\int_{f_1}^{f_2}\frac{A^2(f)}{S_n(f)}\,{\rm d}f,\qquad
 A(f)=\sqrt{\frac{5}{24}}\frac{(G\mathcal{M}_z/c^3)^{5/6}}{\pi^{2/3}D_{\rm L}/c}f^{-7/6},
 \label{eq:snr}
\end{equation}
where $\mathcal{M}_z$ is the redshifted chirp mass, $A(f)$ is the leading-order frequency-domain amplitude, and $S_n(f)$ is the sky-averaged LISA sensitivity of \citet{2019CQGra..36j5011R}, including the confusion noise from Galactic binaries for a four-year mission. The inspiral is terminated at the innermost stable circular orbit (ISCO) of a non-spinning BH with the total redshifted mass, $f_{\rm ISCO}=c^3/[6^{3/2}\pi G(1+z)(m_1+m_2)]$, and the lower limit is the frequency four years earlier for a circular inspiral \citep{peters1964}, within $10^{-5}$--$1$\,Hz. We neglect the merger and ringdown, which mainly increase the S/N of comparable-mass binaries with total masses of $10^5$--$10^7\,\msun$ \citep{1998PhRvD..57.4535F,2008PhRvD..77j4017A}, as well as spin and eccentricity (see Sect.~\ref{sec:caveats}).

\subsection{Expected number of LISA detections}\label{sec:rates}
A merger is detected if it accumulates $\rho\geq8$ during a mission of $T=4$\,yr. The expected number of detections is $\ndet=\sum_i w_iD_i$, where $D_i$ is the detection window of merger $i$, i.e.\ the range of coalescence times, in observer-frame years, for which it accumulates $\rho\geq8$ (this includes binaries that are detected during their inspiral but merge after the mission; Appendix~\ref{app:models}), and $w_i$ is the all-sky rate per observer-frame year of events like merger $i$. Since each sampled galaxy is a present-day galaxy whose NSC and IMBHs were assembled in its main progenitor, we assign each merger the comoving number density of the galaxies that the sample represents, $n_0/N_{\rm gal}$, where $n_0=0.091\,{\rm Mpc^{-3}}$ is the number density of galaxies in the sampled mass range and $N_{\rm gal}=$ \Ngal:
\begin{equation}
 w_i=\frac{n_0}{N_{\rm gal}}\left.\frac{{\rm d}V_{\rm c}/{\rm d}z}{(1+z)\,|{\rm d}t/{\rm d}z|}\right|_{z_i},
 \label{eq:weight}
\end{equation}
where $V_{\rm c}$ is the comoving volume and $(1+z)$ accounts for cosmological time dilation. In a flat cosmology, this simplifies to $w_i=4\pi c\,(n_0/N_{\rm gal})\,D_{\rm c}^2(z_i)$, where $D_{\rm c}$ is the comoving distance: each merger contributes in proportion to the area of the sphere at its comoving distance, and the merger rate density is higher if the same mergers occur within a shorter interval of cosmic time. We refer to this as the \textit{present-day-abundance normalisation}: each host is counted with the number density of its present-day counterparts, also at the time of its mergers. In the alternative \textit{evolving-abundance normalisation}, each host is instead counted with the observed number density of galaxies of the same stellar mass at the redshift of the merger, from the COSMOS2020 survey \citep{2022ApJS..258...11W,2023A&A...677A.184W}. Since massive galaxies were rarer in the past, this gives fewer detections. Neither normalisation follows the growth of the galaxies, so the two estimates are not lower and upper bounds (Sect.~\ref{sec:caveats} and Appendix~\ref{app:models}).

We consider 42 models, including a control model, which vary the gas accretion, the IMBH delivery efficiency (factors of 0.25 to 2), the IMBH masses, the order in which clusters arrive, the fraction of the NSC mass that is delivered by clusters, the epoch of NSC assembly, the merger delay, and the retention of remnants. In the control model, a massive BH is already present in every nucleus. All models are listed in Table~\ref{tab:models} and described in Appendix~\ref{app:models}.
\section{Results}\label{sec:results}

\subsection{Nuclei that receive more than one IMBH}\label{sec:multiple}
\begin{figure*}
\centering
\includegraphics[width=0.95\textwidth]{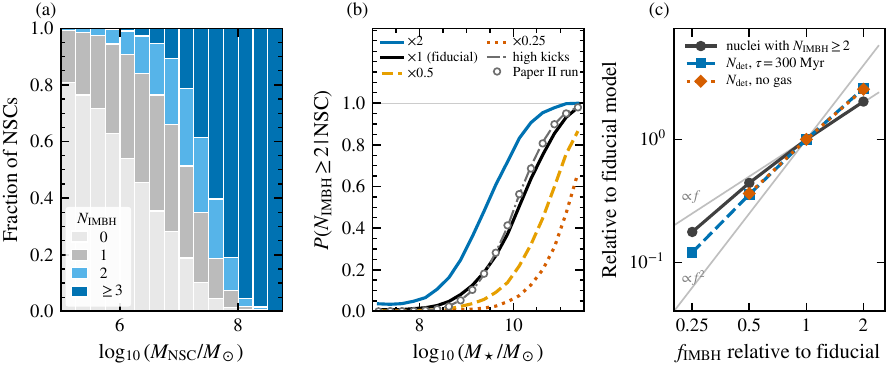}
\caption{Delivery of multiple IMBHs to NSCs. (a) Fraction of NSCs that receive 0, 1, 2, or at least 3 IMBHs as a function of NSC mass in the fiducial model. (b) Probability that an NSC receives at least two IMBHs as a function of the stellar mass of its host galaxy, for the fiducial IMBH delivery efficiencies of \pII\ (low natal kicks; black) and for these efficiencies multiplied by 2, 0.5, and 0.25. The grey dash-dotted line shows the high natal kick probabilities, and the open circles show the original population of \pII\ for the same case. (c) Effect of the delivery efficiency: the number of nuclei with at least two IMBHs and the expected number of LISA detections, relative to the fiducial model, when $f_{\rm IMBH}$ is multiplied by 0.25, 0.5, and 2. Grey lines show linear and quadratic scalings for reference.}
\label{fig:delivery}
\end{figure*}

In our fiducial population, 40\% of the NSCs more massive than $10^5\,\msun$ receive at least one IMBH, \Nmulti\ (13\%) receive at least two, and \Nthree\ (6\%) receive three or more, so nuclei with multiple IMBHs are found in only 4\% of all sampled galaxies. As discussed in \pII, the number of delivered IMBHs increases steeply with NSC mass (Fig.~\ref{fig:delivery}a), since a more massive NSC is assembled from more clusters, which are also more massive on average and more likely to host an IMBH. In terms of the host galaxy (Fig.~\ref{fig:delivery}b), the probability that a nucleated galaxy receives at least two IMBHs is 15\% for $\mstar=10^{9}$--$10^{9.5}\,\msun$, 57\% for $10^{10}$--$10^{10.5}\,\msun$, and above 90\% for $\mstar>10^{11}\,\msun$, and the most massive NSCs receive several tens of IMBHs. Since the delivery efficiency is the most uncertain ingredient of the model, we vary it by multiplying $f_{\rm IMBH}$ by 0.25, 0.5, and 2. Because a binary requires at least two IMBHs, the number of nuclei with multiple IMBHs then changes from \Nmulti\ to \NmultiQuarter, \NmultiHalf, and \NmultiDouble, and the expected number of detections changes even more steeply (Fig.~\ref{fig:delivery}c).

\subsection{Growth histories of the central BHs}\label{sec:growth}
\begin{figure*}
\centering
\includegraphics[width=0.95\textwidth]{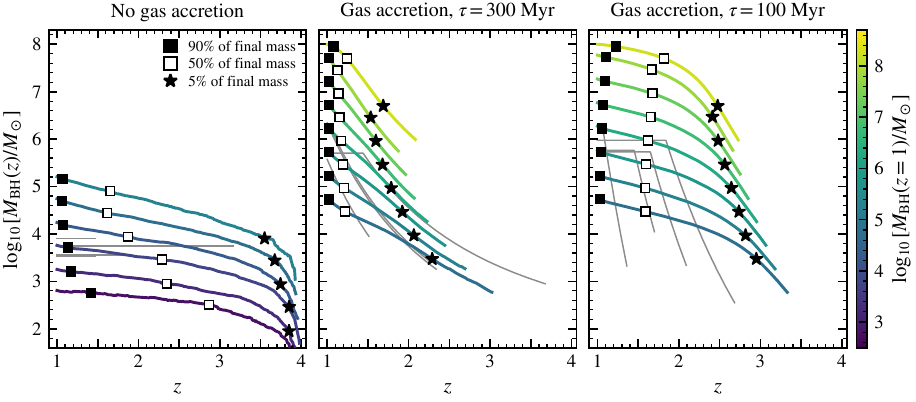}
\caption{Average growth histories of the central BHs, for nuclei grouped by the mass of their central BH at $z=1$ in bins of 0.5\,dex (colours). Each line is the mean BH mass of the nuclei in a bin, including nuclei in which no BH was present yet, plotted down to 1\% of its final value. Thin grey lines show four individual histories in each panel. Filled squares, open squares, and stars mark the redshifts at which the average reaches 90, 50, and 5\% of its final value, following \citet{marconi2004} and \citet{brandt2010}. Left: no gas accretion; middle and right: gas accretion with mass doubling times of 300 and 100\,Myr. In the models with accretion, bins with a final mass below $10^{4.5}\,\msun$ (seeds that arrived shortly before $z=1$) are not shown; only bins with at least 300 nuclei are plotted.}
\label{fig:growth}
\end{figure*}

In Fig.~\ref{fig:growth}, we show the average growth histories of the central BHs, following the presentation of the BH growth histories inferred from the X-ray luminosity function of active galactic nuclei by \citet{marconi2004}, as shown in Fig.~2 of \citet{brandt2010}. Each line shows the mean BH mass as a function of redshift for all nuclei whose central BH has a given mass at $z=1$, the end of the NSC assembly, and the symbols mark when the average reaches 5, 50, and 90\% of this final mass. Individual histories (thin grey lines) consist of steps without gas accretion and of exponential segments with accretion (Fig.~\ref{fig:examples}), but the averages rise gradually, since these steps occur at different times in different nuclei and nuclei without an IMBH contribute zero mass.

Without gas accretion, the central BHs grow only through the delivery of IMBHs and mergers, their final masses are mostly between $10^3$ and $10^5\,\msun$, and half of the final mass is already in place at $z\approx1.6$--2.9, since the first IMBH typically provides a large fraction of it. With gas accretion, the histories are dominated by the exponential growth of the first retained IMBH, and the final mass mainly reflects the time at which it arrived. For $\tau=300$\,Myr, BHs that reach $10^{4.5}$--$10^8\,\msun$ by $z=1$ acquired half of their mass at $z\approx1.1$--1.3 and 5\% at $z\approx1.5$--2.3. For $\tau=100$\,Myr, most central BHs reach the host-dependent cap, and half of their final mass is in place by $z\approx1.6$--1.8. Our histories are shaped by the delivery time of the first IMBH and by the cap, and should not be compared quantitatively with the luminosity-weighted growth of SMBHs inferred by \citet{marconi2004}. The important consequence for the GW signal is that, with accretion, later IMBHs merge with a much more massive BH: compared with the same mergers without accretion, the primary is a median of 7 times (90th percentile 440 times) more massive for $\tau=300$\,Myr, and 410 times (7300 times) for $\tau=100$\,Myr.

\subsection{Properties and detectability of the merging binaries}\label{sec:binaries}
\begin{figure*}
\centering
\includegraphics[width=0.95\textwidth]{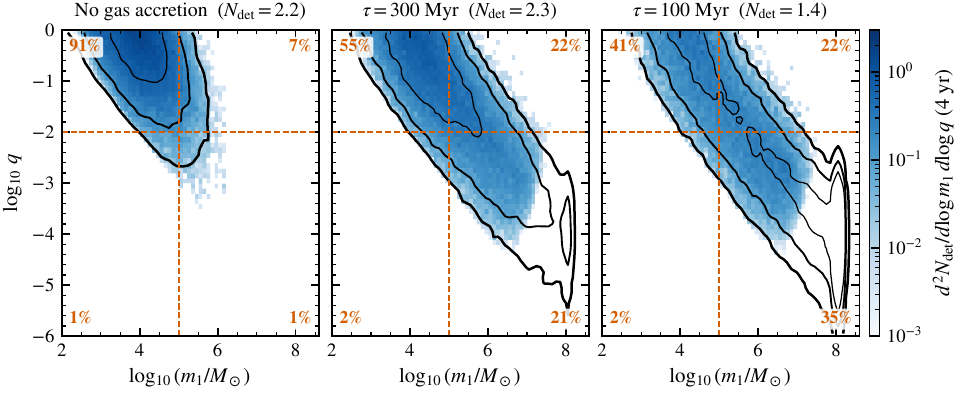}
\caption{Distribution of the mergers in the plane of primary mass and mass ratio for the models without gas accretion (left) and with gas accretion with $\tau=300$ (middle) and 100\,Myr (right). The colour scale shows the expected number of LISA detections in four years per unit $\log m_1$ and $\log q$. Black contours enclose 50, 90, and 99\% (thin to thick lines) of all mergers, weighted by their rate. Dashed lines at $m_1=10^5\,\msun$ and $q=10^{-2}$ divide the plane into four regions, and the percentages give the fraction of the detected mergers in each region. The lower regions include all detections with $q<10^{-2}$; detections with $q<10^{-4}$, which are excluded from our IMRI definition, make up less than 0.5\% in these models. The total number of detections in four years is given above each panel.}
\label{fig:m1q}
\end{figure*}

The models without gas accretion and with $\tau=300$\,Myr produce \NoGasMrg\ and \GasMrg\ mergers, respectively. Accretion increases the number of mergers because remnants are retained more often (71\% compared with 35\%), so that more IMBHs merge with an existing BH instead of re-seeding an empty nucleus. Figure~\ref{fig:m1q} shows the distribution of all mergers and of the detected mergers in the plane of primary mass and mass ratio, divided at $m_1=10^5\,\msun$ and $q=10^{-2}$. Without accretion, 91\% of the detections are comparable-mass ($q\geq10^{-2}$) IMBH binaries with $m_1<10^5\,\msun$. With accretion, the mergers extend along a diagonal band to $m_1\approx10^8\,\msun$ and $q\approx10^{-6}$, since the delivered secondaries do not accrete while the primary grows. Their masses are typically $10^2$--$10^5\,\msun$, with the upper tail described in Sect.~\ref{sec:population}. With $\tau=300$\,Myr, 44\% of the detections have $m_1\geq10^5\,\msun$ and 21\% are IMRIs on to such BHs; with $\tau=100$\,Myr, these fractions are 58 and 35\%.

The detectability of these binaries depends on the frequencies through which they evolve and the time spent in the LISA band. The frequency at the end of the inspiral scales inversely with the total redshifted mass (see the strain tracks in Fig.~\ref{fig:tracks}). Binaries with total masses of $10^3$--$10^4\,\msun$ merge at 0.1--2\,Hz, above the most sensitive part of the LISA band, but they sweep through $10^{-3}$--$10^{-1}$\,Hz during their last months to years and accumulate S/N of tens to hundreds. Binaries of $10^5$--$10^6\,\msun$ merge in the most sensitive part of the band. For sufficiently massive primaries, the redshifted ISCO frequency falls below $10^{-4}$\,Hz, where the LISA sensitivity declines steeply. Such IMRIs can become undetectable despite their large chirp masses (see the detection horizons in Appendix~\ref{app:detect}). As a result, weighting by the observer-frame rate and the time available in the mission, \NoGasFcoal\% of the coalescences during the mission are detected without accretion, compared with \GasFcoal\ and \FastFcoal\% for $\tau=300$ and 100\,Myr. Throughout the paper, detected fractions refer to this rate-weighted definition, unless stated otherwise. For nuclei that receive exactly two IMBHs, growth of the first IMBH increases the S/N of 85\% of the binaries, by up to a factor of 20, while 4\% become undetectable (Appendix~\ref{app:detect}). For $\tau=300$\,Myr, the expected number of detections remains close to that without accretion, although the detected binaries differ substantially.

\subsection{Expected number of LISA detections}\label{sec:rates_results}
\begin{figure}
\centering
\includegraphics[width=\columnwidth]{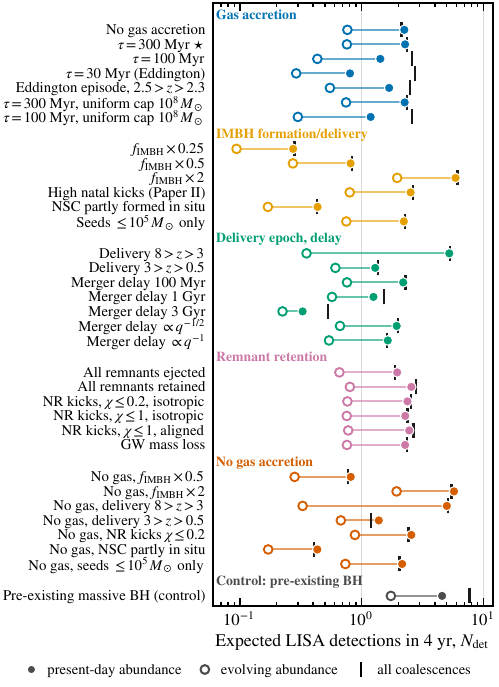}
\caption{Expected number of LISA detections in a four-year mission for the models in Table~\ref{tab:models} (except the delivery and IMBH mass tests), grouped by the type of variation (fiducial model: $\star$). Filled circles show the present-day-abundance normalisation and open circles the evolving-abundance normalisation based on the COSMOS2020 stellar mass function. Vertical ticks show the total number of mergers that coalesce anywhere in the Universe during the four years, whether detected or not (present-day-abundance normalisation). Detections also include binaries that merge after the mission but already reach $\rho\geq8$ during it. This contribution is model-dependent: it is about 5\% in the fiducial models but reaches 10--17\% when mergers occur at lower redshifts (late assembly or a 3\,Gyr delay). Therefore, a filled circle can lie to the right of its tick when nearly all coalescences are detected, and well to the left when many coalescences fall below the LISA band.}
\label{fig:rates}
\end{figure}

The expected number of detections in a four-year mission is shown for all models in Fig.~\ref{fig:rates} and listed in Table~\ref{tab:models}. In the fiducial model with $\tau=300$\,Myr, we expect $\ndet=\GasNdet$, and without gas accretion $\ndet=\NoGasNdet$. Since most mergers are detectable, these numbers are close to the total number of such mergers in the Universe during the mission ($N_{\rm all}=\GasNall$ and \NoGasNall). The number of detections drops only when accretion is fast enough to grow many central BHs in massive hosts above $10^7\,\msun$, to \FastNdet\ for $\tau=100$\,Myr and \EddNdet\ for Eddington-limited accretion.

The number of detections is mainly set by the IMBH delivery efficiency and the epoch of NSC assembly. Multiplying $f_{\rm IMBH}$ by 0.25, 0.5, and 2 gives 0.27, 0.81, and 5.9 detections, approximately following $\ndet\propto f_{\rm IMBH}^{1.5}$. Earlier NSC assembly ($8>z>3$) increases the number of detections to \EarlyNdet, since the same mergers are compressed into a shorter interval of cosmic time and occur at larger comoving distances (Eq.~\ref{eq:weight}), while later assembly ($3>z>0.5$) gives \LateNdet. Merger delays of 1 and 3\,Gyr, during which the central BH continues to accrete, reduce it to \DelayLongNdet\ and \DelayVeryLongNdet, by moving mergers to lower redshifts and by growing more central BHs beyond the LISA band. 
The treatment of remnant retention changes the number of detections by at most 15\% (Appendix~\ref{app:models}).
The evolving-abundance normalisation gives about three times fewer detections for assembly at $4>z>1$ ($\GasNsmf$ for both $\tau=300$\,Myr and without accretion), and 15 times fewer for assembly at $8>z>3$, where massive galaxies were rare. The rate from NSCs assembled at $z>3$ is therefore essentially unconstrained by our approach, and we do not use it to bracket the rate. For assembly at $4>z>1$, the expected counts range from about 0.1 (quarter efficiency, evolving abundance) to about 6 (double efficiency) in four years. These are not confidence limits on the rate, and simultaneous variations of the assumptions could give a wider range.

The detected mergers are hosted by galaxies with $\mstar\approx10^{9}$--$10^{11.3}\,\msun$, peaking at $10^{10.5}$--$10^{11}\,\msun$, and by NSCs of mostly $10^{7}$--$10^{8.5}\,\msun$ (Appendix~\ref{app:hosts}). Their present-day counterparts are massive spiral and early-type galaxies similar to the Milky Way and M31, in which NSCs and SMBHs coexist \citep{Neumayer2020}. Low-mass galaxies are much more numerous, but they rarely receive more than one IMBH. Galaxies with $\mstar<10^{10}\,\msun$, where the model is best supported (Sect.~\ref{sec:caveats}), contribute \GasNdetTen\ detections in four years in the fiducial model with $\tau=300$\,Myr (\InsituNdetTen\ in the partly in situ model; \GasNdetTenHalf\ in the fiducial model for $\mstar<10^{10.5}\,\msun$), with an IMRI fraction of \GasFimriTen\%, compared with \NoGasNdetTen\ detections and \NoGasFimriTen\% without accretion. In only \GasFcl\% of the detections does the arriving IMBH come from a cluster more massive than $10^7\,\msun$, the range in which the IMBH probabilities are most extrapolated.

\begin{figure*}
\centering
\includegraphics[width=0.85\textwidth]{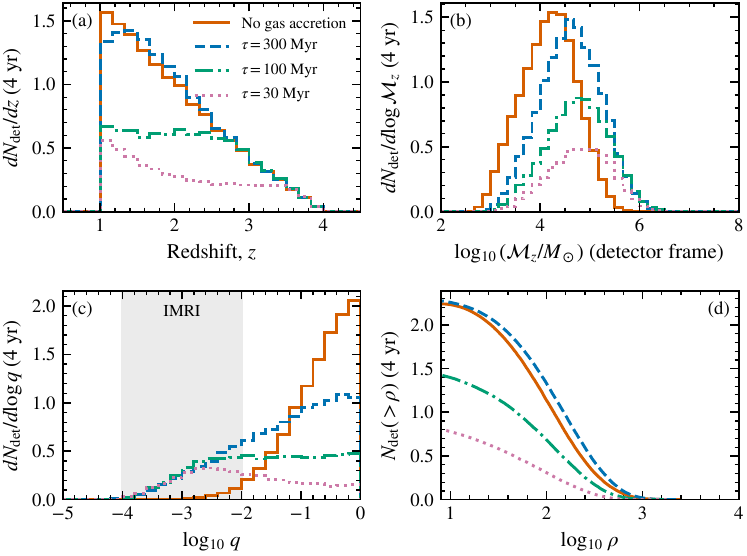}
\caption{Distributions of the expected LISA detections in four years for the models without gas accretion and with mass doubling times of 300, 100, and 30\,Myr: (a) redshift, (b) detector-frame chirp mass, (c) mass ratio, and (d) cumulative number of detections above a given S/N. The shaded band in panel (c) marks the IMRI interval $10^{-4}\leq q<10^{-2}$.}
\label{fig:detected}
\end{figure*}

The distributions of the detected sources are shown in Fig.~\ref{fig:detected}. Their redshift distribution reflects our assumption that NSCs assemble between $z=4$ and 1: 80\% of the detections occur at $z=1.1$--3. Without accretion, the detector-frame chirp masses are $10^{3.2}$--$10^{5.1}\,\msun$ (5th--95th percentiles), and accretion shifts this range up by about half a dex. The median S/N is about 100 without accretion and 130 with $\tau=300$\,Myr, and half of the detections have $\rho>100$. Requiring $\rho\geq15$ instead of 8 reduces $\ndet$ by only about 7\%. The most notable difference between the models is the mass-ratio distribution (Fig.~\ref{fig:detected}c). Without accretion, the detected mass ratios are concentrated above $q\approx0.1$, and the IMRI fraction, which we define as the fraction of detections with $10^{-4}\leq q<10^{-2}$ (i.e.\ heavy IMRIs), is \NoGasFimri\%. With accretion, the distribution extends to $q\approx10^{-4}$ and the IMRI fraction rises to \GasFimri, \FastFimri, and \EddFimri\% for $\tau=300$, 100, and 30\,Myr.
\section{Discussion}\label{sec:discussion}

\subsection{Constraining the formation and growth of seeds with LISA}\label{sec:test}
\begin{figure*}
\centering
\includegraphics[width=0.95\textwidth]{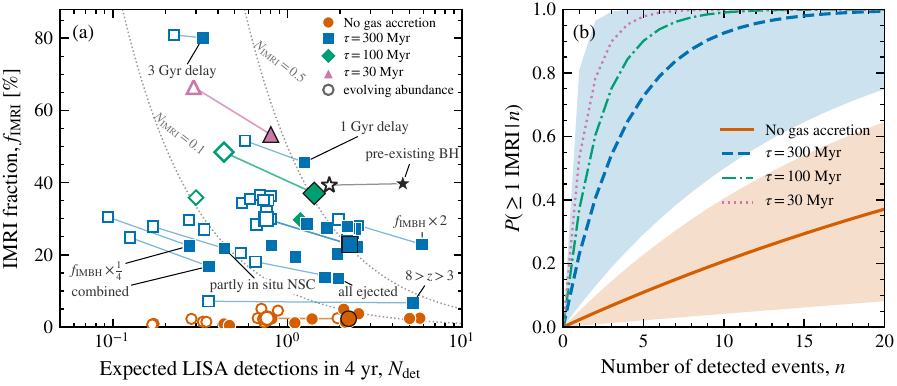}
\caption{(a) IMRI fraction ($10^{-4}\leq q<10^{-2}$) of the expected LISA detections versus the expected number of detections in four years for all 42 models. Colours and symbols show the gas accretion; black stars show the control model with a pre-existing massive BH. Filled (open) symbols use the present-day (evolving) galaxy abundance normalisation; thin lines join the two for the fiducial models (larger symbols) and the labelled variations (Table~\ref{tab:models}). Dotted curves show constant expected numbers of detected IMRIs, $N_{\rm IMRI}=f_{\rm IMRI}N_{\rm det}$.
(b) Probability that $n$ detected mergers from this channel include at least one IMRI, $1-(1-f_{\rm IMRI})^n$, for the fiducial models (present-day normalisation). Shaded bands show the range of all variations without accretion and with $\tau=300$\,Myr, for both normalisations.}
\label{fig:discriminator}
\end{figure*}

Since the mergers studied here follow directly from the seeding scenario of \pI\ and \pII, LISA observations can test it. Within our models, the number of detections mainly traces how many IMBHs are delivered to nuclei, whereas their mass-ratio distribution traces how much the seed grows (Fig.~\ref{fig:discriminator}a). Using them as observational constraints also requires accounting for other merger channels (see below). The number of detections varies by a factor of $\sim20$ between models and is mainly set by how many nuclei receive more than one IMBH, i.e.\ by the efficiency with which clusters form and deliver IMBHs, the fraction of the NSC that they build, and the epoch at which this happens. In contrast, all models without gas accretion (except the control) have IMRI fractions of at most about 5\% (0.4--4.9\% in the present-day-abundance normalisation), regardless of these choices, the order in which clusters arrive, the IMBH masses, the recoil kicks, or the normalisation, whereas the models with growth at 10\% of the Eddington rate or faster have IMRI fractions of 14--80\% (except for early NSC assembly). Changing $f_{\rm IMBH}$ by a factor of eight changes the number of detections by a factor of about 20 but leaves the IMRI fraction close to 23\%, and the partly in situ NSC model gives \InsituNdet\ detections with an IMRI fraction of \InsituFimri\%. Combining this model with arrival in order of decreasing cluster mass and a merger delay $\propto q^{-1}$ (Appendix~\ref{app:models}) gives IMRI fractions of \CombFimri\ and \NoGasCombFimri\% with and without accretion, so the contrast survives, but with only \CombNdet\ detections. The evolving-abundance normalisation increases the IMRI fraction by a factor of about 1.3 in accreting models, while leaving it nearly unchanged in non-accreting models.

Since the central BH grows continuously once it is in place (the first IMBH, or an IMBH that replaces an ejected remnant), the IMRI fraction is set by its total growth time, $t_{\rm grow}$, in units of $\tau$ and limited by the cap, rather than by the interval between successive deliveries. Delivering more IMBHs shortens the intervals but also moves the first delivery earlier, so the cumulative growth at later deliveries hardly changes; this is why the IMRI fraction is insensitive to $f_{\rm IMBH}$. Our models with accretion approximately follow a single relation between the IMRI fraction and the median value of $t_{\rm grow}/\tau$, from 7\% for early assembly, which allows only about one doubling, to \DelayVeryLongFimri\% for a 3\,Gyr merger delay during which the central BH keeps accreting (Fig.~\ref{fig:doublings}). The IMRI fraction therefore constrains the ratio of the duration of NSC assembly to the doubling time rather than the accretion rate alone; the redshift distribution of the detections could help to break this degeneracy.

The statistical power of a single mission is limited. In the fiducial models, the Poisson probability of detecting at least one IMRI from this channel in four years is 41\% with accretion and 5\% without it (72 and 12\% in ten years), and only \InsituPimri\% (\InsituPimriSmf\%) with accretion in the partly in situ model in the present-day (evolving) abundance normalisation. The expected number of detected IMRIs hardly changes for faster growth (\GasNimri, \FastNimri, and \EddNimri\ for $\tau=300$, 100, and 30\,Myr; Fig.~\ref{fig:discriminator}a), so IMRIs become a larger share of fewer detections. Conditional on $n$ detected mergers, the probability of at least one IMRI is $1-(1-\fimri)^n$ (Fig.~\ref{fig:discriminator}b), i.e.\ 73 and 11\% for $n=5$, which is more detections than our fiducial models predict. Treating the numbers of IMRIs and of other detections as independent Poisson variables (with expectation values of \GasNimri\ and \GasNcomp\ with accretion, and \NoGasNimri\ and \NoGasNcomp\ without), exactly one detected IMRI, whatever the number of other detections, favours accretion by a likelihood ratio of about six, whereas a sample without IMRIs favours the model without accretion by a factor of only about 1.6. These ratios do not yet include the uncertainties in the delivery efficiency and the normalisation, or other channels. Assigning an event to the IMRI interval also requires parameter estimation with suitable waveforms. The number of detections provides a complementary constraint: a four-year mission yields no detection with a probability of about 10\% in our fiducial models (50\% in the evolving-abundance normalisation), so a non-detection alone cannot rule out the delivery of IMBHs to galactic nuclei. It would, however, disfavour the most efficient delivery: for twice the fiducial $f_{\rm IMBH}$, its probability is 0.3\% (14\%) in the present-day (evolving) abundance normalisation.

A high IMRI fraction is not unique to the growth of a cluster-delivered seed. In our control model, in which a massive BH drawn from the local BH--stellar mass relation is present in every nucleus at $z=4$, \PreFimri\% of the \PreNdet\ detections are IMRIs (Fig.~\ref{fig:discriminator}a). A high IMRI fraction therefore indicates a central BH much more massive than the delivered IMBHs, however it became massive, whereas a low IMRI fraction disfavours both a pre-existing massive BH and substantial growth of a delivered seed; the diagnostic is more powerful in this direction. Minor mergers of satellites carrying BHs of $10^3$--$10^5\,\msun$ with Milky Way-mass hosts can also produce IMRIs \citep{2025ApJ...986..208B}; semi-analytic models predict that most detected massive BH binaries have $q>10^{-2}$ \citep{2026A&A...706A.196S,2026A&A...714A.516D}, but their contribution to our IMRI interval remains to be quantified. Other channels differ in their secondary masses: about 99\% of our fiducial accreting detections have delivered secondaries of $10^2$--$10^5\,\msun$, whereas IMRIs and extreme mass-ratio inspirals of stellar-mass BHs into massive BHs \citep{2017PhRvD..95j3012B,2018LRR....21....4A,fragione2018d,sedda2020aschen}, including in situ NSC seeds growing through stellar-mass BH mergers \citep{2022ApJ...933..170F,2023PhRvD.108h3012K,2024MNRAS.531..133K}, have secondaries of $\lesssim10^2\,\msun$. IMBH binaries and IMRIs formed within assembling clusters \citep{2025MNRAS.542L..78R,2026MNRAS.549ag986R} and IMBH--stellar BH IMRIs in globular clusters \citep{2025ApJ...988...15L} have lower total masses. The light-seed populations of semi-analytic models, however, overlap with our comparable-mass IMBH binaries \citep{2026A&A...706A.196S}, so channel assignment will require a mixture model using the full distribution of masses, mass ratios, redshifts, and possibly eccentricities, which LISA may still measure for binaries hardened in dense NSCs \citep[\pI;][]{2021MNRAS.508.1174K,2025ApJ...981..203M}.

\subsection{Comparison with other predictions}\label{sec:comparison}
Our fiducial rate of about 0.6 detections per year is low compared with the LISA detection rates of massive BH binaries predicted by semi-analytic models of galaxy formation, which are typically $\gtrsim2$\,yr$^{-1}$ irrespective of the seed model \citep{2020ApJ...904...16B} and range from $\lesssim0.25$ to several hundred per year across models \citep{2026arXiv260500092I}. For light seeds, \citet{2026A&A...706A.196S} predicted 0.3--15 detections per year for binaries of $10^3$--$10^5\,\msun$, \citet{2026A&A...714A.516D} found 32--64 per year at $z\geq4$, and the hierarchically merging NSCs of \citet{2025ApJ...991...58K} give a merger rate of about five per year up to $z=5$. These models do not resolve the delivery of IMBHs by infalling clusters, so our channel is complementary, although adding the rates requires avoiding double counting.

The calculation closest to ours is that of \citet{2022ApJ...939...97F}, who computed merger rates between IMBHs delivered by disrupted star clusters and pre-existing SMBHs given by observed scaling relations, a configuration similar to our control model; in our other models, the central BH is itself built from the delivered IMBHs. \citet{2024A&A...685A.123H} found that tens of IMBHs around SMBHs of $4\times10^5$--$4\times10^7\,\msun$ merge with the SMBH on highly eccentric orbits without forming IMBH--IMBH binaries, and estimated upper limits of 5--500 LISA events per year for an IMBH infall rate of about one per Gyr from \pI. In our population, only 13\% of the NSCs receive more than one IMBH, with a median interval of about 600\,Myr between deliveries, so the rates differ mainly through the assumed host populations.

\subsection{Assumptions and uncertainties}\label{sec:caveats}
\textbf{\textit{Normalisation and galaxy evolution:}} Our population is based on present-day galaxies and their NSC scaling relations, and we assume that all NSCs assemble between $z=4$ and 1 without following galaxy growth. The two normalisations either conserve the comoving number density of the present-day sample or apply the observed abundance at the merger epoch to the present-day stellar mass; neither establishes the progenitor masses or the number of progenitor nuclei, and a self-consistent forecast need not lie between them. Galaxy mergers would also bring together NSCs that may host their own central BHs \citep{2025ApJ...991...58K}, producing additional mergers that we do not include. Among the assumptions about galaxy evolution, the assembly epoch has the largest effect on our predictions (a factor of four between assembly at $3>z>0.5$ and at $8>z>3$), and the rate from early assembly is essentially unconstrained (Sect.~\ref{sec:rates_results}). Assigning each galaxy a main-progenitor mass track, for example from abundance matching, would give a single, better-motivated normalisation and allow the growth cap to be evaluated at the merger redshift; a fully self-consistent treatment requires coupling cluster formation and infall to a model of galaxy assembly \citep{2015ApJ...812...72A,2020ApJ...904...16B,2024A&A...689A.204P}.

\textbf{\textit{IMBH formation and delivery:}} The probabilities that clusters form and deliver an IMBH are based on the MOCCA-SURVEY Database I, as described in \pII. Using the cluster populations of a cosmological semi-analytic model, \citet{2026arXiv260614852T} found that IMBHs delivered to nuclei by migrating clusters reach $\gtrsim10^4\,\msun$ only if the clusters are born very compact (half-mass radii $\lesssim0.5$\,pc), and only $\sim300\,\msun$ otherwise, which would reduce both the masses of our IMBHs and the number of nuclei receiving more than one IMBH. Our adopted delivery probabilities do not explicitly resolve the ejection of IMBHs from their host clusters \citep{2022MNRAS.514.5879M,2026ApJ..1011...78M}, the dependence of their formation on cluster density and metallicity \citep{2024Sci...384.1488F,2024MNRAS.531.3770R,2026MNRAS.549ag986R,2026arXiv260707010D}, or the orbital decay of the clusters, which cosmological zoom-in simulations find to be efficient mainly for clusters above $\sim10^6\,\msun$ \citep{2025MNRAS.538.2255V}. If clusters below $10^6\,\msun$ deliver no IMBHs, the number of detections halves (\NoLowNdet), but the IMRI fractions change little (\NoLowFimri\ and \NoGasNoLowFimri\% with and without accretion; Appendix~\ref{app:models}).

\textbf{\textit{Massive hosts:}} Most detections come from galaxies with $\mstar\approx10^{10}$--$10^{11}\,\msun$, where several ingredients of our model are least secure. Cluster migration has been found to be efficient mainly in galaxies with $\mstar\lesssim10^{10}\,\msun$ \citep{2026A&A...709A.109H,2026arXiv260614852T}, consistent with the close link between NSCs and globular cluster systems in low-mass galaxies \citep{sanchez-janssen2019}. The NSCs of galaxies with $\mstar\gtrsim10^9\,\msun$ are thought to have formed predominantly in situ \citep{Neumayer2020,fahrion2021,2022A&A...658A.172F}, whereas we assemble the entire NSC from clusters. Massive hosts are also the most likely to contain a massive BH from another channel already at $z\sim1$--3. To test the first two points, we ran a variation in which the fraction of the NSC mass delivered by clusters decreases from unity at $\mstar\leq10^9\,\msun$ to 0.2 at $10^{11}\,\msun$ (by 0.4 per dex), the rest forming in situ without IMBHs, comparable to the in situ fractions of up to 80\% found by \citet{2015ApJ...812...72A}. 
This reduces the number of nuclei with multiple IMBHs by a factor of 3.3 and the number of detections by a factor of about five, to \InsituNdet\ in four years, while the IMRI fractions (\InsituFimri\ and \NoGasInsituFimri\% with and without accretion) remain within the ranges of the other models. The channel therefore persists, at a lower level (\GasNdetTen\ detections from galaxies with $\mstar<10^{10}\,\msun$ in the fiducial model; Sect.~\ref{sec:rates_results}), in the regime in which the model ingredients are best supported, and its expected number of detections is sensitive to the origin of the NSCs in massive galaxies.

\textbf{\textit{Gas accretion:}} We model gas accretion as continuous exponential growth with a constant doubling time and a cap, which is a crude description of an episodic process with a low duty cycle. In simulations of a dwarf galaxy, an NSC captures gas and sustains the growth of a central IMBH, at about 1\% of the Eddington rate \citep{2025MNRAS.544.2467S}. What matters for the mass ratios is the cumulative growth, so a short Eddington-limited episode at $2.5>z>2.3$ superimposed on the fiducial growth changes the IMRI fraction only moderately (\BurstFimri\%), but reduces the number of detections to \BurstNdet, since more central BHs in massive hosts reach $10^7\,\msun$. With a uniform cap of $10^8\,\msun$ instead of our host-dependent cap, the $\tau=300$\,Myr model is unchanged (\CapGlobalNdet\ detections), whereas the $\tau=100$\,Myr model gives \FastGlobalNdet\ detections and an IMRI fraction of \FastGlobalFimri\%, with central BHs more massive than their NSC in 82\% of the nuclei; such BHs are observed, so a comparison with the joint BH, NSC, and host-galaxy mass distributions is needed to judge these models. IMBHs could also grow before they become the central BH, and tidal disruptions could add growth \citep{stone2017,sakurai2019}.

\textbf{\textit{Binary evolution, recoil, and multiple IMBHs:}} We assume that each binary merges promptly once the second IMBH arrives. This relies on the simulations of \pI, which followed merging clusters with a total mass of $\sim10^5\,\msun$ and IMBHs with $q\gtrsim0.1$, and its application to NSCs of $10^8\,\msun$ and $q\sim10^{-3}$ is an extrapolation. Constant delays of 1 and 3\,Gyr, during which the central BH keeps accreting, reduce the number of detections by about 45 and 85\% (Sect.~\ref{sec:rates_results}) and increase the IMRI fraction. A constant delay ignores that, although the sinking of the delivered IMBH by dynamical friction depends on its own mass, its final inspiral and the hardening of the binary take longer for smaller $q$. Scaling the delay as $q^{-1/2}$ or $q^{-1}$ (100\,Myr at $q=0.1$, i.e.\ 10\,Gyr at $q=10^{-3}$ for $q^{-1}$; Appendix~\ref{app:models}) gives \DelayQhalfNdet\ and \DelayQoneNdet\ detections with IMRI fractions of \DelayQhalfFimri\ and \DelayQoneFimri\%. Unlike a constant delay, a mass-ratio-dependent delay lowers the IMRI fraction, because the low-$q$ mergers are moved to lower redshifts or beyond the present day, but it remains well above that of the models without accretion. Delays also increase the number of cases in which a third IMBH arrives before the binary has merged (\DelayLongFov\% of the detections and \DelayLongFovImri\% of the detected IMRIs for a 1\,Gyr delay). In such cases, three-body interactions could eject one of the IMBHs, lead to the exchange of binary components, or drive the binary to a faster merger through eccentricity excitation \citep{hoffman2007,2010MNRAS.402.2308A,2019MNRAS.486.4044B,2025arXiv251009743S}, which we do not model. In the simulations of \pI\ that started with three IMBHs, two of them usually formed a binary. These interactions occur in the massive NSCs that dominate the detections and should be studied with direct $N$-body simulations. The retention of the merger remnants changes the number of detections by at most 15\% (Sect.~\ref{sec:rates_results}). We compare the recoil kicks with the escape speed of the NSC alone, whereas in the massive galaxies that dominate the detections, that of the whole galaxy can reach several hundred km\,s$^{-1}$, so that a remnant kicked out of the NSC may remain bound and return to the centre \citep[as in the dwarf-galaxy merger of][]{2026arXiv261038767P}. Our threshold prescription is therefore conservative for these hosts, and the model in which all remnants are retained (\RetainAllNdet\ detections, with an IMRI fraction of \RetainAllFimri\%) may be more representative there. However, if accretion aligns the spins of the BHs with the orbit and spins them up \citep{king2008,2025MNRAS.544.2467S}, the kicks would be smaller and the IMRI fraction slightly larger (aligned spins; Table~\ref{tab:models}).

\textbf{\textit{GW modelling:}} We use a leading-order, circular, inspiral-only signal terminated at the Schwarzschild ISCO and a sky-averaged sensitivity (Appendix~\ref{app:detect}). Ending the inspirals at the prograde ISCO of a central BH with spin 0.9 increases the detections from \GasNdet\ to \GasNa\ and the IMRI fraction from \GasFimri\ to \GasFimriA\% for $\tau=300$\,Myr. As the central BH grows mainly by accretion, its spin depends on the accretion geometry \citep{king2008}; our aligned-spin and spin-0.9 tests only illustrate its effects, and IMRI spin measurements could also probe the growth history \citep{2023LRR....26....2A}. GW emission circularises the eccentric binaries of \pI\ to $e<0.01$ before the final four years (Appendix~\ref{app:detect}). Data gaps from the expected duty cycle of about 80\% would reduce our numbers by up to 20\%.
\section{Summary and conclusions}\label{sec:conclusions}
We have extended our population synthesis of the delivery of IMBHs to galactic nuclei by merging star clusters (\pII) to predict the GW signals of the mergers that occur when more than one IMBH reaches the same NSC. We followed the delivery, growth, merger, and retention of IMBHs in \Nnsc\ NSCs assembled from \Ncl\ star clusters, computed the S/N of every merger, and estimated the expected number of LISA detections for 42 model variations. Our main conclusions are as follows.
\begin{enumerate}
\item About 13\% of NSCs more massive than $10^5\,\msun$ receive at least two IMBHs. The probability increases steeply with galaxy mass, from about 15\% at $\mstar\approx10^{9}$--$10^{9.5}\,\msun$ to more than 90\% above $10^{11}\,\msun$, and the detected mergers are hosted mainly by galaxies with $\mstar\approx10^{10}$--$10^{11}\,\msun$ and NSCs of $10^{7}$--$10^{8.5}\,\msun$.
\item In our fiducial model, LISA would detect about \GasNdet\ mergers from this channel in four years (\GasNsmf\ in the evolving-abundance normalisation), with median S/N of about 130 (100 without accretion) and at the redshifts of the assumed NSC assembly; about 92\% of the coalescences during the mission are detected (99\% without accretion). If the NSCs of massive galaxies form partly in situ, the count decreases by a factor of about five; in the fiducial model, galaxies with $\mstar<10^{10}\,\msun$ alone contribute \GasNdetTen\ detections. Across our models, the counts span about 0.1--6 for assembly at $4>z>1$; this range is not a confidence interval, and the rate from early assembly is essentially unconstrained.
\item Without gas accretion, the detections are comparable-mass IMBH binaries with primary masses of $10^3$--$10^5\,\msun$, and only \NoGasFimri\% are IMRIs ($10^{-4}\leq q<10^{-2}$). If the central BH grows at about 10\% of the Eddington rate, more than 40\% of the detections involve central BHs of $10^5$--$10^7\,\msun$, and the IMRI fraction increases to \GasFimri\%; faster accretion increases it to \FastFimri--\EddFimri\%, but reduces the number of detections as more central BHs grow beyond the LISA band.
\item The IMRI fraction is set by the cumulative growth of the central BH since it started to grow, i.e.\ by its growth time in units of the doubling time. Its enhancement by gas accretion persists across our variations of the delivery efficiency, the fraction of the NSC delivered by clusters, the order in which clusters arrive, and the IMBH masses: it ranges from 14 to 80\% across our models with accretion (7\% for early assembly), and is at most about 5\% in all models without accretion except the control. Combining a partly in situ NSC, arrival in order of decreasing cluster mass, and a merger delay $\propto q^{-1}$ preserves this contrast (\CombFimri\ and \NoGasCombFimri\%), but reduces the number of detections to \CombNdet. A pre-existing massive central BH also gives a high IMRI fraction (\PreFimri\% in our control model), so a low IMRI fraction is the more diagnostic outcome. In the fiducial models, the probability of detecting at least one IMRI in four years is 41\% with seed growth through gas accretion and 5\% without it (\InsituPimri\% with accretion if NSCs form partly in situ), and a single detected IMRI favours accretion by a likelihood ratio of only about six, before marginalising over the other uncertainties. Since LISA already detects most coalescences in the fiducial models, a longer mission would mainly improve the statistics (ten years would raise this probability to about 70\%), but a firm test also requires modelling competing channels.
\item Gas accretion increases the retention of merger remnants and the number of successive mergers in the same nucleus, but it does not necessarily make the mergers louder: for nuclei that receive exactly two IMBHs, accretion increases the S/N of 85\% of the mergers, while 4\% become undetectable. Estimates based on the strain at a single frequency close to the merger strongly underestimate the detectability of these binaries.
\end{enumerate}
Within our models, LISA can therefore test the seeding and growth pathway of \pI\ and \pII: the number of detections constrains the delivery efficiency, their mass ratios the growth of the seed, and a non-detection would disfavour the most efficient delivery. Constraining the pathway with observations will also require accounting for other merger channels. The main uncertainties in our predictions are the efficiency of IMBH formation and delivery, the origin of the NSCs in massive galaxies, the cosmic epoch of NSC assembly, and the dynamics of nuclei that receive several IMBHs. Coupling the delivery of IMBHs to a cosmological model of galaxy and NSC assembly, and following the interactions between multiple IMBHs with direct $N$-body simulations, would turn the test proposed here into a quantitative constraint on SMBH formation from cluster-born IMBHs.

\section*{Data availability}
The merger catalogues of all models in Table~\ref{tab:models} are available at \url{https://doi.org/10.5281/zenodo.24517257}.

\begin{acknowledgements}
The population synthesis approach used here was developed in collaboration with Melvyn B. Davies and Ross P. Church in \pII, and AA is grateful to them for many discussions about this project. AA thanks the participants of the LISA Astrophysics Working Group meeting (2021), MODEST-23, and MODEST-24 for feedback on preliminary versions of this work. This research was funded in part by the National Science Centre (NCN), Poland, grant No. 2024/55/D/ST9/02585. For the purpose of Open Access, the author has applied a CC BY public copyright licence to any Author Accepted Manuscript (AAM) version arising from this submission. Part of this work was carried out within the now concluded POLONEZ BIS project No. 2021/43/P/ST9/03167, co-funded by the Polish NCN and the EU Horizon 2020 Marie Sk{\l}odowska-Curie grant agreement No. 945339. This work made use of the Python packages NumPy \citep{2020Natur.585..357H}, SciPy \citep{2020NatMe..17..261V}, and Matplotlib \citep{2007CSE.....9...90H}. The AI assistants Claude Code (Anthropic) and Codex (OpenAI) were used to improve the language and readability of the text, to help write and check the analysis and plotting code, and to format LaTeX tables. AA reviewed and verified all outputs and takes full responsibility for the scientific content and accuracy of this paper.
\end{acknowledgements}

\begin{appendix}
\section{Model details and variations}\label{app:models}
\begin{figure}
\centering
\includegraphics[width=\columnwidth]{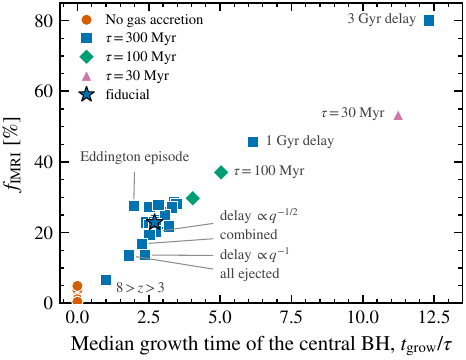}
\caption{IMRI fraction of the detections versus $t_{\rm grow}/\tau$, the time for which the central BH has been growing before a detected merger (since the first IMBH arrived or an IMBH replaced an ejected remnant) in units of the doubling time, taken as the median over the detections of each model. Below the cap, $t_{\rm grow}/\tau$ is the number of mass doublings. All models except the control model are shown (present-day-abundance normalisation); models without gas accretion are placed at zero. The star marks the fiducial model, and the unlabelled squares around it are its variations in Table~\ref{tab:models}.}
\label{fig:doublings}
\end{figure}
\begin{table*}
\caption{Expected LISA detections in a four-year mission for all models. $N_{\rm mrg}$ is the number of merger events in the catalogue. $N_{\rm all}$ is the number of mergers occurring anywhere in the Universe during four observer years, and $N_{\rm det}$ the number detected with $\rho\geq8$ (including sources observed only during their inspiral), both in the present-day-abundance normalisation. $N_{\rm det}^{\rm SMF}$ uses the evolving-abundance normalisation with the COSMOS2020 stellar mass function (the range gives the 16th--84th percentiles from its posterior). $f_{\rm IMRI}$ and $f_{\rm IMRI}^{\rm SMF}$ are the fractions of detections, in the two normalisations, with $10^{-4}\leq q<10^{-2}$, $f_{\rm heavy}$ the fraction with $m_1\geq10^5\,M_\odot$, and $N_{\rm det}^{\chi=0.9}$ is $N_{\rm det}$ when inspirals are terminated at the prograde ISCO of a BH with spin 0.9. Monte Carlo errors on $N_{\rm det}$ are $\lesssim3\%$ and those on $f_{\rm IMRI}$ (host bootstrap) are at most 0.6 percentage points. The expected number of detected IMRIs is $N_{\rm det}f_{\rm IMRI}$.}
\label{tab:models}
\centering
\small
\setlength{\tabcolsep}{4.6pt}
\begin{tabular}{lrrrrrrrrr}
\hline\hline
Model & $N_{\rm mrg}$ & $N_{\rm all}$ & $N_{\rm det}$ & $N_{\rm det}^{\rm SMF}$ & $f_{\rm IMRI}$ & $f_{\rm IMRI}^{\rm SMF}$ & $f_{\rm heavy}$ & $N_{\rm det}^{\chi=0.9}$ & $z_{\rm med}$\\
\hline
\multicolumn{10}{l}{\textit{Gas accretion}}\\
\quad No gas accretion & 39{\,}874 & 2.13 & 2.24 & 0.76 (0.75--0.78) & 2.3\% & 2.4\% & 8\% & 2.24 & 1.81\\
\quad $\tau=300$ Myr (fiducial) & 45{\,}442 & 2.36 & 2.28 & 0.76 (0.74--0.77) & 22.9\% & 29.9\% & 44\% & 2.40 & 1.84\\
\quad $\tau=100$ Myr & 50{\,}167 & 2.59 & 1.43 & 0.43 (0.43--0.44) & 37.0\% & 48.5\% & 58\% & 1.76 & 2.14\\
\quad $\tau=30$ Myr (Eddington) & 52{\,}402 & 2.73 & 0.80 & 0.29 (0.29--0.30) & 53.3\% & 66.5\% & 69\% & 1.16 & 1.96\\
\quad $\tau=300$ Myr + Eddington episode at $2.5>z>2.3$ & 48{\,}034 & 2.48 & 1.68 & 0.55 (0.54--0.56) & 27.5\% & 34.3\% & 44\% & 1.99 & 1.97\\
\quad $\tau=300$ Myr, uniform cap $10^8\,M_\odot$ & 45{\,}443 & 2.36 & 2.26 & 0.75 (0.73--0.76) & 23.0\% & 29.9\% & 44\% & 2.39 & 1.85\\
\quad $\tau=100$ Myr, uniform cap $10^8\,M_\odot$ & 50{\,}169 & 2.59 & 1.19 & 0.30 (0.29--0.30) & 29.7\% & 35.8\% & 53\% & 1.41 & 2.33\\
\multicolumn{10}{l}{\textit{IMBH formation and delivery ($\tau=300$ Myr)}}\\
\quad $f_{\rm IMBH}\times0.25$ & 5{\,}625 & 0.28 & 0.27 & 0.09 (0.09--0.10) & 22.5\% & 30.5\% & 46\% & 0.29 & 1.76\\
\quad $f_{\rm IMBH}\times0.5$ & 16{\,}539 & 0.84 & 0.81 & 0.27 (0.27--0.28) & 22.6\% & 29.6\% & 45\% & 0.86 & 1.79\\
\quad $f_{\rm IMBH}\times2$ & 115{\,}717 & 6.14 & 5.91 & 1.96 (1.93--1.99) & 22.9\% & 29.8\% & 41\% & 6.24 & 1.89\\
\quad High natal kicks (Paper II) & 50{\,}207 & 2.64 & 2.53 & 0.80 (0.78--0.82) & 22.1\% & 29.9\% & 46\% & 2.68 & 1.88\\
\quad NSC partly formed in situ & 8{\,}822 & 0.43 & 0.44 & 0.17 (0.17--0.17) & 21.8\% & 27.8\% & 42\% & 0.45 & 1.70\\
\quad Seeds $\leq10^5\,M_\odot$ only & 43{\,}965 & 2.28 & 2.22 & 0.75 (0.74--0.76) & 22.5\% & 29.7\% & 41\% & 2.34 & 1.83\\
\multicolumn{10}{l}{\textit{Delivery epoch and merger delay ($\tau=300$ Myr)}}\\
\quad Delivery $8>z>3$ & 41{\,}362 & 5.31 & 5.25 & 0.35 (0.34--0.37) & 6.7\% & 7.1\% & 21\% & 5.27 & 4.13\\
\quad Delivery $3>z>0.5$ & 47{\,}365 & 1.36 & 1.29 & 0.61 (0.60--0.62) & 28.6\% & 35.5\% & 49\% & 1.43 & 1.36\\
\quad Merger delay 100 Myr & 46{\,}022 & 2.30 & 2.20 & 0.76 (0.75--0.77) & 25.0\% & 32.2\% & 47\% & 2.34 & 1.79\\
\quad Merger delay 1 Gyr & 49{\,}619 & 1.52 & 1.25 & 0.57 (0.56--0.58) & 45.6\% & 51.6\% & 72\% & 1.49 & 1.42\\
\quad Merger delay 3 Gyr & 40{\,}278 & 0.53 & 0.33 & 0.22 (0.22--0.23) & 80.1\% & 80.9\% & 91\% & 0.52 & 0.83\\
\quad Merger delay $\propto q^{-1/2}$ & 43{\,}291 & 1.98 & 1.94 & 0.66 (0.65--0.68) & 20.3\% & 28.4\% & 41\% & 2.04 & 1.84\\
\quad Merger delay $\propto q^{-1}$ & 33{\,}787 & 1.62 & 1.64 & 0.54 (0.53--0.55) & 13.7\% & 20.5\% & 33\% & 1.69 & 1.91\\
\multicolumn{10}{l}{\textit{Remnant retention ($\tau=300$ Myr)}}\\
\quad All remnants ejected & 34{\,}990 & 1.89 & 1.96 & 0.66 (0.65--0.67) & 13.5\% & 18.1\% & 28\% & 1.98 & 1.86\\
\quad All remnants retained & 53{\,}416 & 2.80 & 2.56 & 0.80 (0.79--0.82) & 28.1\% & 36.3\% & 53\% & 2.78 & 1.91\\
\quad NR kicks, $\chi\leq0.2$, isotropic & 49{\,}019 & 2.55 & 2.38 & 0.76 (0.75--0.78) & 25.9\% & 33.7\% & 49\% & 2.56 & 1.88\\
\quad NR kicks, $\chi\leq1$, isotropic & 45{\,}856 & 2.38 & 2.28 & 0.76 (0.74--0.77) & 23.5\% & 31.0\% & 45\% & 2.42 & 1.85\\
\quad NR kicks, $\chi\leq1$, aligned & 51{\,}171 & 2.67 & 2.46 & 0.78 (0.76--0.79) & 27.2\% & 35.1\% & 51\% & 2.66 & 1.90\\
\quad GW mass loss & 45{\,}433 & 2.36 & 2.28 & 0.76 (0.75--0.77) & 22.9\% & 29.9\% & 44\% & 2.40 & 1.84\\
\multicolumn{10}{l}{\textit{No gas accretion}}\\
\quad No gas, $f_{\rm IMBH}\times0.5$ & 14{\,}853 & 0.77 & 0.81 & 0.28 (0.28--0.29) & 2.3\% & 2.3\% & 7\% & 0.81 & 1.75\\
\quad No gas, $f_{\rm IMBH}\times2$ & 99{\,}818 & 5.47 & 5.74 & 1.94 (1.91--1.97) & 2.4\% & 2.4\% & 8\% & 5.74 & 1.87\\
\quad No gas, delivery $8>z>3$ & 39{\,}874 & 5.14 & 5.01 & 0.33 (0.32--0.34) & 2.4\% & 1.4\% & 8\% & 5.01 & 4.17\\
\quad No gas, delivery $3>z>0.5$ & 39{\,}874 & 1.20 & 1.38 & 0.68 (0.66--0.69) & 2.2\% & 2.5\% & 8\% & 1.38 & 1.27\\
\quad No gas, NR kicks $\chi\leq0.2$ & 46{\,}118 & 2.43 & 2.56 & 0.88 (0.87--0.90) & 3.7\% & 4.5\% & 16\% & 2.56 & 1.78\\
\quad No gas, NSC partly in situ & 8{\,}170 & 0.41 & 0.43 & 0.17 (0.17--0.17) & 0.9\% & 0.9\% & 3\% & 0.43 & 1.68\\
\quad No gas, seeds $\leq10^5\,M_\odot$ only & 38{\,}318 & 2.04 & 2.15 & 0.74 (0.72--0.75) & 1.3\% & 1.3\% & 1\% & 2.15 & 1.81\\
\multicolumn{10}{l}{\textit{Delivery and IMBH mass tests ($\tau=300$ Myr or no gas accretion)}}\\
\quad Massive clusters arrive first & 45{\,}993 & 2.50 & 2.27 & 0.70 (0.69--0.71) & 27.2\% & 36.6\% & 52\% & 2.46 & 1.97\\
\quad No gas, massive clusters first & 38{\,}261 & 2.15 & 2.26 & 0.72 (0.71--0.74) & 1.6\% & 2.2\% & 9\% & 2.26 & 1.91\\
\quad No IMBHs from clusters $<10^6\,M_\odot$ & 22{\,}708 & 1.19 & 1.12 & 0.33 (0.33--0.34) & 19.4\% & 27.0\% & 54\% & 1.19 & 1.89\\
\quad No gas, no IMBHs from clusters $<10^6\,M_\odot$ & 19{\,}286 & 1.04 & 1.10 & 0.34 (0.33--0.35) & 1.2\% & 1.4\% & 12\% & 1.10 & 1.85\\
\quad Log-uniform IMBH mass fraction & 43{\,}702 & 2.28 & 2.21 & 0.73 (0.72--0.74) & 27.8\% & 35.1\% & 33\% & 2.32 & 1.83\\
\quad No gas, log-uniform IMBH mass fraction & 39{\,}063 & 2.09 & 2.10 & 0.71 (0.70--0.72) & 4.9\% & 5.1\% & 4\% & 2.10 & 1.80\\
\quad Combined & 7{\,}093 & 0.35 & 0.35 & 0.13 (0.12--0.13) & 16.8\% & 24.8\% & 37\% & 0.36 & 1.95\\
\quad No gas, combined & 8{\,}043 & 0.44 & 0.47 & 0.17 (0.17--0.17) & 0.4\% & 0.7\% & 3\% & 0.47 & 1.86\\
\multicolumn{10}{l}{\textit{Control: pre-existing massive central BH (no gas accretion)}}\\
\quad Pre-existing massive BH (control) & 122{\,}942 & 7.69 & 4.58 & 1.74 (1.70--1.78) & 39.7\% & 39.3\% & 51\% & 5.72 & 2.12\\
\hline
\end{tabular}
\end{table*}

\textbf{\textit{Merger delays}}: In three variations, the merger occurs 100\,Myr, 1\,Gyr, or 3\,Gyr after the binary forms. In two further variations, the delay depends on the mass ratio $q$ at the time the binary forms, $t_{\rm d}=100\,{\rm Myr}\,(q/0.1)^{-\alpha}$, with $\alpha=1/2$ or $\alpha=1$, as a crude representation of the slower final inspiral and hardening of low-$q$ pairs. During the delay, the central BH continues to accrete gas (even if it is the less massive component), while the delivered IMBH does not grow. IMBHs delivered in the meantime wait until the binary has merged before pairing with the remnant. Such cases (\DelayLongFovUnw\% of the mergers, \DelayLongFov\% of the detections, and \DelayLongFovImri\% of the detected IMRIs for a 1\,Gyr delay) could involve interactions between three or more IMBHs, which we do not model. Mergers that would occur after the present day are not included; they make up 3 and 25\% of the mergers that would otherwise occur for delays of 1 and 3\,Gyr, and 6 and 26\% for the $q$-dependent delays with $\alpha=1/2$ and 1. Limiting the delay with $\alpha=1$ to 3\,Gyr changes the IMRI fraction by only one percentage point.

\textbf{\textit{Recoil kicks:}} In the recoil models, we compute the kick $v_{\rm k}$ of every merger from fits to numerical-relativity simulations \citep{Campanelli2007,gonzalez2007,Lousto2012}, in the form given by \citet{gerosa2019} \citep[see also][]{2023MNRAS.523.4227A}. The dimensionless spin magnitudes of both BHs are drawn uniformly between 0 and $\chi_{\rm max}=0.2$ or 1, with isotropic or aligned orientations. These spins are redrawn at each merger; we do not propagate remnant spins or model their evolution through accretion. The recoil variants therefore test phenomenological spin distributions. The remnant is retained if $v_{\rm k}$ is smaller than the central escape speed of the NSC, $v_{\rm esc}=(2GM/a)^{1/2}$, for a Plummer profile with scale radius $a$, where $M$ is the mass of the clusters that have arrived by the time of the merger and the effective radius scales as $r_{\rm eff}\propto M^{0.33}$, so that the escape speed increases as the NSC assembles. At $z=1$, the NSCs hosting mergers have a median escape speed of 130\,km\,s$^{-1}$ (10th--90th percentiles of 50--270\,km\,s$^{-1}$), compared with a maximum kick of about 175\,km\,s$^{-1}$ for non-spinning BHs. The recoil models therefore retain the remnants more often than the $q\leq0.15$ threshold (82\% of the remnants for $\chi\leq0.2$), since the escape speeds of the massive NSCs that host most of the mergers exceed the kicks of moderately unequal-mass binaries. With $\tau=300$\,Myr, they give \KickLowNdet\ and \KickHighNdet\ detections for $\chi\leq0.2$ and 1, within 10\% of the threshold model; without accretion, they increase the number of detections by 14\%, to \NoGasKickNdet.

\textbf{\textit{Detection window:}} For a merger whose inspiral ends at an observer time $t_{\rm c}$ after the start of the mission, the S/N is computed from Eq.~(\ref{eq:snr}) over the part of its frequency evolution that falls within the four-year mission. The detection window is $D=\int{\rm d}t_{\rm c}\,\Theta[\rho(t_{\rm c})-8]$, which includes coalescences during the mission and binaries that merge after the mission but already accumulate $\rho\geq8$ during it. Since our binaries accumulate most of their S/N in the final days to months before the merger, the latter contribute only about 5\% of the detections in the fiducial models, and 10--17\% when the mergers occur at lower redshifts (late assembly or a 3\,Gyr delay), unlike IMRIs with stellar-mass secondaries, which can be detected long before they plunge \citep{2026arXiv261112496M}.

\textbf{\textit{Normalisation:}} Our sample consists of present-day galaxies, whereas the mergers occur at $z\sim1$--4, so we need to decide how many such hosts existed at the time of each merger. The present-day-abundance normalisation (Eq.~\ref{eq:weight}) assumes that each present-day galaxy had a single main progenitor in which its NSC formed, so the number density of the hosts does not change with redshift. The evolving-abundance normalisation instead gives each host the observed number density of galaxies with the same stellar mass at the redshift of the merger. For hosts of $10^{10.5}$--$10^{11}\,\msun$, which dominate the detections, galaxies of this mass were about 2, 4, and 10 times rarer at $z=1$, 2, and 3 than today, which is why this normalisation gives about three times fewer detections and favours lower redshifts. Neither choice is fully consistent: at the time of the mergers, the progenitor of a present-day galaxy was less massive, and therefore more common, than galaxies of its present-day mass, but our NSCs and IMBHs are drawn from present-day scaling relations. Galaxy mergers would increase the number of progenitor nuclei, but decrease the probability that any one of them receives more than one IMBH, so the net effect on our rates is uncertain in sign. In the evolving-abundance normalisation, $w_i$ is multiplied by $\phi(\mstar,z_i)/\phi_0(\mstar)$, where $\phi_0$ is the local GSMF used to draw the sample and $\phi(\mstar,z)$ is the COSMOS2020 GSMF for $0.2<z\leq7.5$ \citep{2023A&A...677A.184W}. For the fiducial models, its statistical uncertainty from the joint posterior samples of the GSMF parameters is about 2\%; this does not include uncertainties in nucleation, delivery, growth, or galaxy assembly. The posterior preserves parameter covariances within each redshift bin and treats the bins as independent. Events outside the survey interval receive zero weight in this alternative, which also limits its interpretation, especially for early assembly. About 92\% of the detections in this normalisation come from galaxies above the COSMOS2020 mass-completeness limits.

\textbf{\textit{Statistical estimates:}} The probabilities in Sect.~\ref{sec:test} treat the numbers of detected events as independent Poisson variables. For an expected number of detections $N_{\rm det}$, of which $N_{\rm IMRI}=f_{\rm IMRI}N_{\rm det}$ are IMRIs and $N_{\rm c}=N_{\rm det}-N_{\rm IMRI}$ are other mergers, the probability of no detection is $\exp(-N_{\rm det})$, and that of at least one IMRI is $1-\exp(-N_{\rm IMRI})$. Conditional on $n$ detections, each of which is an IMRI with probability $f_{\rm IMRI}$, the probability of at least one IMRI is $1-(1-f_{\rm IMRI})^n$ (Fig.~\ref{fig:discriminator}b). The likelihood ratio between the models with (subscript a) and without (subscript 0) accretion for exactly one detected IMRI, whatever the number of other detections, is $\exp[-(N_{\rm IMRI,a}-N_{\rm IMRI,0})]\,N_{\rm IMRI,a}/N_{\rm IMRI,0}\approx\LRimri$, using the unrounded values $N_{\rm IMRI,a}=\GasNimriPrec$ and $N_{\rm IMRI,0}=\NoGasNimriPrec$ of the fiducial models. For a sample without IMRIs, the ratio in favour of the model without accretion is $\exp(N_{\rm IMRI,a}-N_{\rm IMRI,0})\approx\LRnone$. These estimates assume that every detected event can be assigned to this channel and to the correct mass-ratio interval, and they do not include the uncertainties in the model ingredients.

\textbf{\textit{Model variations:}} All 42 models in Table~\ref{tab:models} use the same galaxies, clusters, and random numbers. Without the mean offset of $-0.05$\,dex in the NSC masses (Sect.~\ref{sec:population}), which we keep for consistency with \pII, 7\% more NSCs would receive more than one IMBH and the numbers of detections would be about 10\% higher, while the IMRI fractions would change by less than one percentage point. Besides the doubling times of 30--300\,Myr and no accretion, the gas accretion variations include a short Eddington-limited episode at $2.5>z>2.3$ superimposed on $\tau=300$\,Myr, and a uniform cap of $10^8\,\msun$ instead of the host-dependent cap. Placing the host-dependent cap at the mean BH--stellar mass relation or $2\sigma$ above it, instead of $1\sigma$, changes the number of detections by less than 2\% and the IMRI fraction by less than one percentage point for $\tau=300$\,Myr. For $\tau=100$\,Myr, where the central BH has reached the cap in most mergers, these caps give 1.67 and 1.29 detections and IMRI fractions of 38 and 34\% (\FastNdet\ and \FastFimri\% for $1\sigma$), so a weaker cap lowers both. The IMBH delivery efficiencies are multiplied by 0.25, 0.5, or 2, or replaced by the values that \pII\ derived for high natal kicks of stellar-mass BHs (see below). The NSC assembly occurs at $8>z>3$ or $3>z>0.5$ instead of $4>z>1$. The retention variations include models in which all remnants are ejected or retained, the recoil kick models, and a model in which a fraction $0.05\times4\eta$ of the total mass is radiated, where $\eta=m_1m_2/(m_1+m_2)^2$. In the partly in situ NSC variation, only the clusters that make up a fraction $f_{\rm acc}=1-0.4\log_{10}(\mstar/10^9\,\msun)$ (limited to 0.2--1) of the NSC mass deliver IMBHs, and the remaining mass forms in situ; this simple prescription is meant to illustrate the transition from cluster-dominated to in situ-dominated NSC growth at $\mstar\sim10^9\,\msun$ \citep{Neumayer2020,fahrion2021,2022A&A...658A.172F}. In the control model, every nucleus contains a BH with a mass drawn from the BH--stellar mass relation of \citet{greene2019rev} with a scatter of 0.5\,dex at $z=4$, which does not accrete; all delivered IMBHs then merge with this BH. The sampler does not impose a strict upper seed-mass cut, and seeds up to $1.3\times10^6\,\msun$ occur. We retain this tail for consistency with \pII, but it depends on extrapolating the cluster prescription to clusters of $\sim10^8\,\msun$, which are effectively galactic nuclei. In the seed-mass variation, seeds above $10^5\,\msun$ are discarded, which gives \SeedCapNdet\ detections both with and without accretion. The high natal kick variation does not increase the overall probability of forming an IMBH, but shifts it towards more massive clusters. In the MOCCA models used by \pII, strong natal kicks remove most stellar-mass BHs from low-mass clusters, so that no IMBH can be built up there through BH mergers, whereas massive clusters that lose their BHs contract and form IMBHs more readily through runaway collisions. The probability is therefore zero below $10^5\,\msun$, decreases from 0.16 to 0.13 for $10^5$--$5\times10^5\,\msun$, and increases from 0.25 to 0.33 for $10^6$--$10^7\,\msun$; it is unchanged for the other cluster masses. Our implementation then gives \NmultiHigh\ NSCs with more than one IMBH, compared with \Nmulti\ in the fiducial model and 22\,533 in the original population of \pII. IMBHs are delivered more often to massive NSCs, which are built from more massive clusters, and less often to the NSCs of low-mass galaxies. The rate-weighted number of nuclei with mergers is almost unchanged, but each of them has on average 2.7 instead of 2.3 mergers, so the number of detections increases by about 10\%, while the IMRI fraction is unchanged (Table~\ref{tab:models}). The efficiency, assembly epoch, in situ fraction, seed-mass, and recoil variations are also repeated without gas accretion.

\textbf{\textit{Delivery and IMBH mass tests:}} In the fiducial population, the cluster masses follow an approximately log-normal mass function: $\log_{10}(M_{\rm cl}/\msun)$ has a mode of 6.41 and a standard deviation of 0.52 (as in \pII, its distribution is formally itself log-normal, but with a relative width of 0.08 it is very close to a normal distribution), truncated so that the clusters of each NSC add up to its mass. The IMBH mass is a fraction of the cluster mass drawn uniformly between the mass-dependent limits of \pII\ (from $1\times10^{-4}$--$3\times10^{-4}$ to $0.9\times10^{-2}$--$1.5\times10^{-2}$, decreasing with cluster mass), and the delivery times of the clusters in each NSC are independent of their masses. Since the IMRI fraction without accretion depends on how unequal the delivered IMBHs are and on whether the most massive one arrives first, we ran three further pairs of models, with and without gas accretion. In the first, the delivery times of the clusters in each NSC are reassigned in order of decreasing cluster mass, as expected if dynamical friction brings the most massive clusters in first; the most massive IMBH then usually becomes the central BH and the later IMBHs are smaller. In the second, clusters below $10^6\,\msun$ deliver no IMBHs, as suggested by the inefficient orbital decay of less massive clusters \citep{2025MNRAS.538.2255V}. In the third, the IMBH mass fraction is drawn log-uniformly between the same limits, which broadens the IMBH mass distribution towards low masses. The IMRI fractions are \MassOrderFimri, \NoLowFimri, and \LogSeedFimri\% with accretion and \NoGasMassOrderFimri, \NoGasNoLowFimri, and \NoGasLogSeedFimri\% without it. Arrival in order of decreasing mass produces few IMRIs without accretion, because only 8\% of the uniformly drawn mass fractions are below $10^{-3}$ (median $5\times10^{-3}$), so two IMBHs rarely differ in mass by more than a factor of 100; the broader log-uniform distribution gives the highest IMRI fraction of the models without accretion. Finally, a combined model applies the partly in situ NSC, arrival in order of decreasing cluster mass, and the delay $\propto q^{-1}$ together (20\% of its mergers would occur after the present day). It gives \CombNdet\ detections with an IMRI fraction of \CombFimri\% with accretion and \NoGasCombNdet\ detections with \NoGasCombFimri\% without it, and the probability of detecting at least one IMRI in four years with accretion falls to \CombPimri\%. Monte Carlo errors on the IMRI fractions, estimated by resampling the nuclei so that the mergers in the same nucleus are kept together, are at most \FimriErrMax\ percentage points.

Figure~\ref{fig:doublings} shows the IMRI fraction of the detections as a function of the median of $t_{\rm grow}/\tau$ of the central BH at the time of each detected merger, i.e.\ its growth time in units of the doubling time, which equals the number of doublings only while the BH is below the cap, where $t_{\rm grow}$ is the time since the current central BH started to grow, i.e.\ since the first IMBH arrived or an IMBH replaced an ejected remnant (including the merger delay when the central BH keeps accreting during it). Early assembly ($8>z>3$) allows only about one doubling and gives an IMRI fraction of 7\%; ejecting all remnants frequently resets the central BH (14\%); merger delays of 1--3\,Gyr, during which the central BH keeps accreting, increase it to \DelayLongFimri--\DelayVeryLongFimri\%; and faster accretion gives \FastFimri\ and \EddFimri\% for $\tau=100$ and 30\,Myr. The models with accretion approximately follow a single relation, with deviations for $\tau=30$\,Myr, in which many central BHs reach the cap, and for the short Eddington-limited episode, whose additional doublings are not counted in $t_{\rm grow}/\tau$. The two $q$-dependent delay models lie several percentage points below the variations of the fiducial model with similar $t_{\rm grow}/\tau$, since the low-$q$ mergers that they delay are moved to lower redshifts or beyond the present day.

\section{Detectability}\label{app:detect}
\begin{figure*}
\centering
\includegraphics[width=0.96\textwidth]{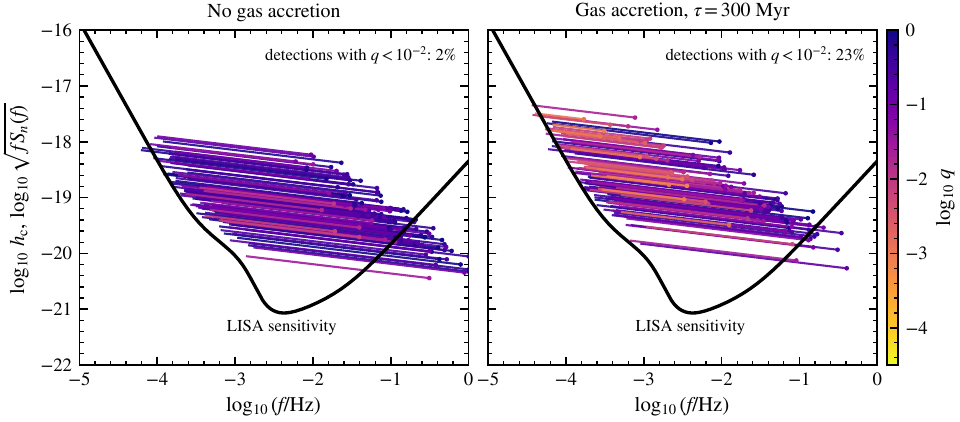}
\caption{Characteristic strain $h_{\rm c}$ of 120 detected mergers during their final four years before the ISCO (dots), drawn at random in proportion to their detection rate, for the models without gas accretion (left) and with $\tau=300$\,Myr (right). The colour of each track shows its mass ratio. The black line shows the sky-averaged LISA sensitivity $\sqrt{fS_n(f)}$ of \citet{2019CQGra..36j5011R}. The percentage of detections with $q<10^{-2}$ is given in each panel.}
\label{fig:tracks}
\end{figure*}

Figure~\ref{fig:tracks} shows the characteristic strain tracks of a random sample of detected binaries. Here $h_{\rm c}(f)=2f\,(4/5)^{1/2}A(f)$, where $A(f)$ is the leading-order frequency-domain amplitude defined in Eq.~(\ref{eq:snr}), so that $\rho^2=\int[h_{\rm c}(f)/h_{\rm n}(f)]^2\,{\rm d}\ln f$ with $h_{\rm n}=[fS_n(f)]^{1/2}$; the height of a track above the sensitivity curve therefore shows its contribution to the S/N per logarithmic frequency interval.

\begin{figure*}
\centering
\includegraphics[width=0.96\textwidth]{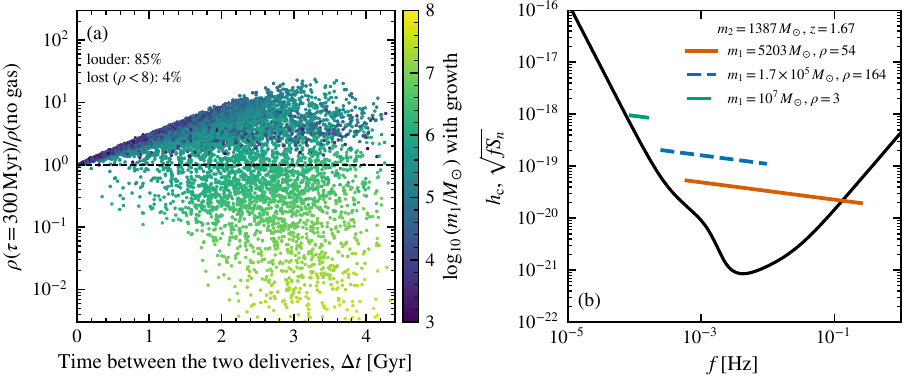}
\caption{(a) Ratio of the S/N with and without gas accretion ($\tau=300$\,Myr) for the mergers in nuclei that receive exactly two IMBHs, as a function of the time between the two deliveries. Colours show the mass of the grown primary, and the fractions of mergers that become louder and that become undetectable with accretion are given in the panel. (b) Characteristic strain during the final four years before the ISCO for a binary with $m_2=1387\,\msun$ at $z=1.67$, for primary masses of $5203\,\msun$ (no accretion), $1.69\times10^5\,\msun$ (grown with $\tau=300$\,Myr), and $10^7\,\msun$, compared with the LISA sensitivity.}
\label{fig:pairs}
\end{figure*}

\begin{figure}
\centering
\includegraphics[width=\columnwidth]{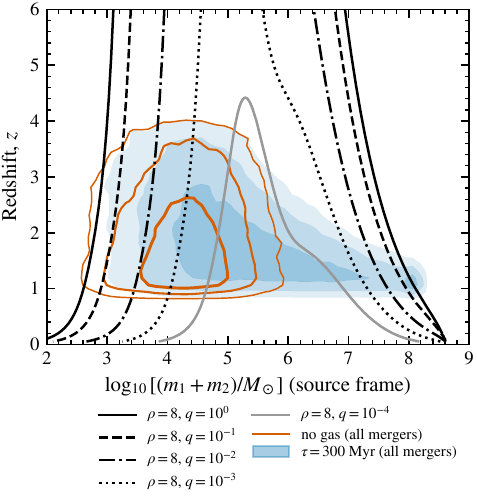}
\caption{LISA detection horizon ($\rho=8$ in the final four years) in the plane of source-frame total mass and redshift, for mass ratios between 1 and $10^{-4}$ (lines); binaries below each line are detectable. The orange contours and blue shaded regions enclose 50, 90, and 99\% of all mergers, weighted by their rate, without gas accretion and with $\tau=300$\,Myr.}
\label{fig:horizon}
\end{figure}

In Fig.~\ref{fig:pairs}a, we compare the S/N of the mergers in the 12{\,}792 nuclei that receive exactly two IMBHs, with and without gas accretion. Since the IMBH masses and delivery times are the same in both models, the only difference is the growth of the first IMBH. For most binaries, accretion increases the S/N by a factor that grows with the interval between the deliveries and reaches $\sim20$ for intervals of $\sim3$\,Gyr. For long intervals, however, some first IMBHs grow above $10^6$--$10^7\,\msun$ and the merger occurs at frequencies where LISA is less sensitive, as illustrated for an example binary in Fig.~\ref{fig:pairs}b. For this binary ($m_1=5203\,\msun$ and $m_2=1387\,\msun$ at $z=1.67$), our S/N of 54 agrees with that computed with the code of \citet{2019CQGra..36j5011R}.

Estimates of detectability that compare the characteristic strain at a single frequency, close to the merger, with the sensitivity curve can be misleading for these binaries, which accumulate most of their S/N at $10^{-3}$--$10^{-1}$\,Hz, well before they merge. For the 10\,560 pairs of IMBHs in nuclei with exactly two deliveries in the original population of \pII\ (with high natal kicks), such single-frequency estimates suggest that about 17\% of the mergers are detectable without accretion and 70\% with $\tau=300$\,Myr. The S/N values integrated over the final four years show that 99 and 92\% of these mergers (unweighted, i.e.\ counting each pair once) are detectable.

Figure~\ref{fig:horizon} compares the LISA detection horizon for different mass ratios with the distributions of the mergers. Comparable-mass binaries with total masses between $\sim10^{3.1}$ and $10^{6.9}\,\msun$ are detectable beyond $z=6$. The horizon shrinks for low mass ratios: IMRIs with $q=10^{-3}$ are detectable to $z=6$ only for total masses of $\sim10^{4.6}$--$10^{5.6}\,\msun$, and IMRIs with $q=10^{-4}$ at most to $z\approx4.4$, and only below $z\approx2$ for total masses above $10^{6}\,\msun$.

\textbf{\textit{GW modelling assumptions:}} The spin of the central BH matters more for IMRIs than for comparable-mass binaries: terminating the inspirals at the prograde ISCO of a BH with spin 0.9 \citep{1972ApJ...178..347B} increases the number of detections from \GasNdet\ to \GasNa\ for $\tau=300$\,Myr and from \FastNdet\ to \FastNa\ for $\tau=100$\,Myr. The binaries in \pI\ reach eccentricities $e\gtrsim0.9$ during hardening, but GW emission circularises them efficiently \citep{peters1964}. For binaries that decouple from stellar hardening with $e=0.9$--0.99 when their GW merger time is 10\,Myr, the eccentricity has decreased to $e<0.01$ by the start of the final four years before the merger, for all total masses ($\leq10^8\,\msun$) and mass ratios ($m_2\geq100\,\msun$) in our models at $z=1.5$. At a fixed peak GW frequency of $10^{-4}$\,Hz in the detector frame, which the lighter binaries cross long before the mission, $e$ can still reach 0.1--0.3 for total masses of $\sim10^3\,\msun$, but is below 0.05 above $5\times10^3\,\msun$ and at most about 0.06 for IMRIs of $\gtrsim10^5\,\msun$. The circular approximation is therefore adequate unless later three-body interactions re-excite the eccentricity. The statement that IMRIs on to central BHs above $\sim10^7\,\msun$ fall below the band relies on the extrapolation of the sensitivity of \citet{2019CQGra..36j5011R} below $10^{-4}$\,Hz, where the LISA requirements are not formally specified \citep{2024arXiv240207571C}. We have also assumed continuous observation, whereas the mission definition foresees a duty cycle of about 80\% \citep{2024arXiv240207571C}; since most of our sources accumulate their S/N in the final days to months before the merger, data gaps would reduce the expected numbers by up to 20\%. Differences between the sensitivity curve of \citet{2019CQGra..36j5011R} and the current mission design mainly affect the lowest and highest frequencies, and would mostly alter the detectability of the most massive IMRIs. Waveforms for the IMRI regime \citep{as2007,2018LRR....21....4A} and a Bayesian treatment of detection and parameter estimation are beyond the scope of this paper.

\section{Host galaxies of the detected mergers}\label{app:hosts}

\begin{figure*}
\centering
\includegraphics[width=0.95\textwidth]{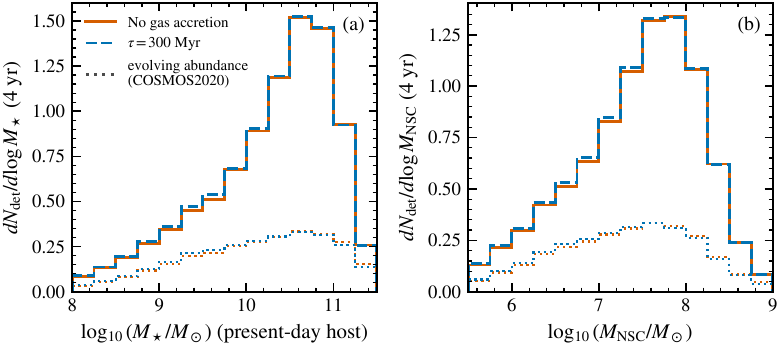}
\caption{Expected number of LISA detections in four years per unit logarithmic assigned galaxy stellar mass (a) and NSC mass (b), without gas accretion (orange) and with $\tau=300$\,Myr (blue). Solid and dashed lines show the present-day-abundance normalisation, in which the mass labels refer to present-day hosts, and dotted lines the evolving-abundance normalisation, in which the same labels are treated as masses at the merger epoch.}
\label{fig:hosts}
\end{figure*}

Figure~\ref{fig:hosts} shows the stellar masses of the host galaxies and the NSC masses that contribute to the expected detections. In the present-day-abundance normalisation, the contribution peaks at $\mstar\approx10^{10.5}$--$10^{11}\,\msun$ and $\mnsc\approx10^{7.5}$--$10^{8}\,\msun$, since the high probability of multiple delivery in massive NSCs outweighs the lower abundance of massive galaxies. In the evolving-abundance normalisation, massive hosts are suppressed because massive galaxies were rarer at $z\gtrsim1$. The distributions are nearly identical with and without gas accretion, since accretion changes the properties of the mergers in a nucleus but not which nuclei host them.

Since the ingredients of our model are least secure in massive hosts (Sect.~\ref{sec:caveats}), we also list the contributions of different host masses. In the fiducial model with $\tau=300$\,Myr, galaxies with $\mstar<10^{10}$, $10^{10}$--$10^{10.5}$, $10^{10.5}$--$10^{11}$, and $>10^{11}\,\msun$ contribute 31, 23, 33, and 13\% of the detections in the present-day-abundance normalisation, and 43, 21, 22, and 14\% in the evolving-abundance normalisation. NSCs above $10^7\,\msun$ host 73\% (63\%) of the detections. The IMRI fraction is almost the same in all these host-mass ranges (22--24\% with accretion), whereas without accretion it increases from 1 to 5\% with host mass, probably because more IMBHs, and therefore more mergers that grow the central BH, reach the massive NSCs. The contrast between the models with and without accretion is therefore not produced by the massive hosts alone. In the partly in situ NSC model, which reduces the number of IMBHs delivered to massive NSCs, galaxies with $\mstar<10^{10}\,\msun$ contribute 48\% of the detections.

\end{appendix}
\end{document}